\documentclass{article}
\usepackage{graphicx} 
\usepackage{amsmath,amssymb,amsthm,graphicx,epstopdf,indentfirst,enumerate,mathrsfs,geometry}
\usepackage{authblk}
\usepackage{booktabs}
\usepackage[all]{xy}
\newtheorem*{proposition*}{Proposition}

\usepackage{pifont}
\usepackage{bm}
\usepackage{hyperref}
\usepackage{tikz}
\usepackage{dynkin-diagrams}
\usepackage{color}
\usepackage{xcolor}

\title{On the GPPV Invariants for Seifert Manifolds Associated with the Arnold 14 Unimodal Singularities}

\author[1]{Yue DI\thanks{Email: diyue826@gmail.com}}
\author[1,2]{Shanzhong SUN\thanks{Email: sunsz@cnu.edu.cn}}

\affil[1]{Department of Mathematics, Capital Normal University, Beijing 100048 P. R. China}
\affil[2]{Academy for Multidisciplinary Studies, Capital Normal University, Beijing 100048, P. R. China}
\date{December 2026}

\begin{document}

\maketitle

\begin{abstract} 
The GPPV invariants for the Seifert manifolds associated
with the Arnold $14$ unimodal singularities are cumputed. We confirm their conjectural relation to WRT invariants. Their asymptotics and quantum modularity are also explored through resurgence theory.
\end{abstract}



\tableofcontents


\section{Introduction}


We compute the Gukov-Pei-Putrov-Vafa (GPPV) invariant (\cite{GPPV20}) for the Seifert manifolds corresponding to the Arnold unimodal singularities as done by Hikami for Witten-Reshetikhin-Turaev (WRT) invariant (\cite{Hikami11}).

One of the main goals of the singularity theory is to classify the singular structures in increasing complexity. For isolated singularities, there are two highly appealing classes according to Arnold, namely the simple singularities and unimodal singularities.

Simple singularities are the ones with only a finite number of non-equivalent classes emerging from the deformations (\cite{AGLV98} and references therein), and they are also called the ADE singularities because of their deep connections with the Dynkin diagrams of simple Lie groups. Such ADE patterns are ubiquitous and provide intriguing relationships among diverse topics in mathematics and mathematical physics.     

Unimodal singularities are those with one parameter family of inequivalent deformations, and there are $14$ classes of such singularities (\cite{AGLV98}). Arnold noticed the mysterious relations between their Dogachev numbers and Gabrielov numbers coming from the resolutions and deformations of the singularities correspondingly, and named such phenomenon strange duality. In the literature, there are various attempts to understand the Arnold's strange duality: the mirror symmetry, the polar duality and the weight system (please refer to \cite{Saito98, Roan99, Kobayashi08, Hikami11, Ebeling17} for a sample of the references).

It is well known that such quasihomogeneous hypersurface singularities are related to the closed oriented Seifert three-manifolds, and the interplay between these two topics is fascinating. Our study falls into this category.

Since 1980's, topological quantum field theory provides for three manifolds many interesting invariants such as the Jones polynomials for the knots, WRT invariants and GPPV invariants, to name a few.

WRT invariant was defined by Reshetikhin and Turaev (\cite{RT91}) in terms of the colored Jones Polynomial for a link based on the pioneering supersymmetric and topological quantum field theory interpretation by Witten (\cite{Witten89}). WRT invariants for Seifert manifolds were studied by Lawrence and Rozansky (\cite{Rozansky95, LR99}) which inspired Lawrence-Zagier (\cite{LZ99}) to discover the remarkable modular properties of WRT invariants. Such modular objects was named by Zagier quantum modular forms (\cite{Zagier10}), among which Ramanujan's mock theta functions are the prominent examples. Hikami (\cite{Hikami06}) investigated the Seifert manifolds associated with the ADE singularities from this viewpoint.

Hikami (\cite{Hikami11}) further considered the $SU(2)$ WRT invariants for the Seifert manifolds corresponding to the Arnold's unimodal singularities. He showed the relation to the vector valued quantum modular forms, and explained the strange duality through the linking pairings. 

GPPV invariant was defined by Gukov, Pei, Putrov and Vafa (\cite{GPPV20}) using also ideas from supersymmetric quantum field theory, and it is conjectured to be a categorification of WRT invariant. A rigorous mathematical definition of the invariant is not yet established in its full generality, and there is a working definition at least for the plumbed manifolds. A general conjecture relating the radial limit of the GPPV invariants at the roots of unity to the WRT invariants was proposed (loc. cit.). There are many recent works devoted to the calculations, modularities and the conjecture for these invariants, please refer to \cite{CCFGH19, GM21} and references therein for details and references.

A promising manner (\cite{GMP16}) to get the GPPV invariants from the WRT invariant is through the resurgence theory initiated by \'{E}calle. Han-Li-Sauzin-Sun (\cite{HLSS23}) studied the modulairty of partial theta series in terms of the resurgence theory, which is a building block for the modularity of WRT invariants and GPPV invariants. The basic lesson is that the modularity of partial theta series is due to Stokes structures in the Borel plan and the discrete Fourier transforms.

For Seifert fibered homology spheres, Andersen-Han-Li-Mistergard-Sauzin-Sun (\cite{AHLMSS25}) proved the quantum modularity of the GPPV invariant, establish the relation between the GPPV invariant and the WRT invariant at a general root of unity, confirm Witten's asymptotic expansion conjecture through resurgence theory.

In the current paper, we compute the GPPV invariants for the Seifert manifolds associated with the unimodal singularities and confirm the conjectural relation to WRT invariants, we also study their asymptotics and quantum modularity through resurgence theory.

One interesting feature of the Arnold unimodal singularities is that their Dogachev numbers which correspond to the Seifert invariant $p_1, p_2$ and $p_3$ are {noncoprime!}. As a manifestation, the period of the partial theta series appearing in the GPPV invariants are not $2P$ with $P$ simply $p_1p_2p_3$, which differs from the case with coprime $p_1, p_2$ and $p_3$.

The organization of the paper is as follows. In \S 2, we introduce the Arnold unimodal singularities and their associated Seifert manifols with their plumbing trees. After a brief introduction to WRT invariants and GPPV invariants in \S 3, in \S 4 we present the computations of the GPPV invariant in details in the case of $E_{14}$ and leave the other cases in \S 6, and we also notice an interesting formula for the period of the coefficients of the partial theta series appearing in the GPPV invariants as building blocks in terms of the noncoprime $p_1,p_2, p_3$. \S 5 is devoted to the confirmation of the conjectural relation between GPPV invariants and the WRT invariant. In \S 6, we show a complete list for each singularity and its corresponding Seifert manifold its GPPV invariants, relation to WRT invariants, asymptotics and modularity. We conclude the paper with some perspectives and speculations.

{\bf Acknowledgments.} Both authors are partially supported by the National Key R\&D
Program of China (2020YFA 0713300), NSFC (Nos. 12171327, 12261131498).
We would like to thank Yong Li for the careful reading of the draft and valuable comments on the improvements.


\section{Unimodal singularities and Seifert manifolds}

\subsection{Seifert manifold associated to a singularity}


We consider a weighted homogeneous polynomial $f(x,y,z)$ with weight $(d_1, d_2, d_3)$ and homogenous degree $d$ which means that, for any nonzero complex number $t \in \mathbb{C}^*$, 
$$f(t^{d_1}x, t^{d_2}y, t^{d_3}z) = t^d f(x,y,z).$$
We assume that the algebraic variety $V_f= \{ (x,y,z) \in \mathbb{C}^3 \mid f(x,y,z) = 0 \}$ has an isolated singularity at the origin. The $\mathbb{C}^*$-action above is free on $V_f \setminus \{0\}$.
Then we intersect $V_f$ with a sufficiently small 5-sphere $S^5$ centered at the origin in $\mathbb{C}^3$. The intersection 
$Y = V_f \cap S^5$ is a closed and oriented 3-manifold. The restriction of the $\mathbb{C}^*$-action to $S^5$ induces an $S^1$-action on $Y$,  preserving its fibered structure. This $S^1$-action is free, and its orbits naturally form the fibers of a Seifert fibration, endowing $Y$ with a Seifert fibered structure.
The topology of such a Seifert manifold is completely classified by its Seifert invariant $(g; b_0; (p_1, q_1), (p_2, q_2), (p_3, q_3))$, where $g$ is the genus of the base for which we will focus on the case of $g=0$ later on and $b_0 \in \mathbb{Z}$. Three pairs of coprime integers $(p_i, q_i)$ satisfying $p_j > 1$ and $ 1 \leq q_j < p_j$ characterize the singular fibers. For each pair, $p_j$ is the multiplicity of the exceptional fiber, and $q_j$ specifies its local twist.
There is a standard algorithm for determining the Seifert invariant of the weight system $(d_1, d_2, d_3,d)$ and the polynomials $f$. 

The fundamental group of
\(Y=Y(0;b_0;(p_1,q_1),(p_2,q_2),(p_3,q_3))\) admits the presentation (\cite[p.~133]{Hikami11})
\[
\pi_1(Y)
=
\left\langle
x_1,x_2,x_3,h
\ \middle|\
h \text{ is central},\ 
x_i^{p_i}=h^{-q_i}\ (i=1,2,3),\ 
x_1x_2x_3=h^{b_0}
\right\rangle .
\]
Here \(h\) represents a regular Seifert fiber, and \(x_i\) corresponds to the
\(i\)-th exceptional fiber.

Taking the abelianization gives the first homology group
\[
H_1(Y;\mathbb Z)
\cong
\left\langle
x_1,x_2,x_3,h
\ \middle|\
p_i x_i+q_i h=0\ (i=1,2,3),\
x_1+x_2+x_3-b_0h=0
\right\rangle .
\]





For the Seifert manifold associated with the Arnold unimodal singularities, the Seifert invariant takes the standard form. This concept will be introduced in detail in the next section.


\subsection{Arnold's unimodal singularities}


In singularity theory, isolated singularity can be classified by the dimension of there versal deformation space. Unimodal singularities are those for which this dimension is one, meaning that up to a set of measure zero, only one complex parameter is required to describe the equivalence classes of singularities in their versal deformations.  

Arnold provided a complete classification of unimodal singularities for complex surfaces. There are 14 types, denoted by 
\[E_{12}, E_{13}, E_{14}, Z_{11}, Z_{12}, Z_{13}, W_{12}, W_{13}, Q_{10}, Q_{11}, Q_{12}, S_{11}, S_{12}, U_{12}.\]
Each type is defined by a specific weighted homogeneous polynomial. The complete list of these singularities and their associated numerical invariants are presented in Table 1.
\begin{table}
\centering
\setlength{\tabcolsep}{1pt}
\begin{tabular}{|c|c|c|c|c|c|}
\hline
Singularity & Defining polynomial & Weights \& Degree & Dolgachev numbers & $H_{1}(M;\mathbb{Z})$ & Gabrielov numbers \\
& $f(x,y,z)$ & $(d_{1},d_{2},d_{3};d)$ & $(p_{1},p_{2},p_{3})$ & & $(\gamma_{1},\gamma_{2},\gamma_{3})$ \\
\hline
$E_{12}$ & $x^{7}+y^{3}+z^{2}$ & $(6, 14, 21; 42)$ & $(2, 3, 7)$ & 0 & $(2, 3, 7)$ \\
$E_{13}$ & $x^{5}y+y^{3}+z^{2}$ & $(4, 10, 15; 30)$ & $(2, 4, 5)$ & $\mathbb{Z}_{2}$ & $(2, 3, 8)$ \\
$E_{14}$ & $x^{8}+y^{3}+z^{2}$ & $(3, 8, 12; 24)$ & $(3, 3, 4)$ & $\mathbb{Z}_{3}$ & $(2, 3, 9)$ \\
$Z_{11}$ & $x^{5}+xy^{3}+z^{2}$ & $(6, 8, 15; 30)$ & $(2, 3, 8)$ & $\mathbb{Z}_{2}$ & $(2, 4, 5)$ \\
$Z_{12}$ & $x^{4}y+xy^{3}+z^{2}$ & $(4, 6, 11; 22)$ & $(2, 4, 6)$ & $\mathbb{Z}_{2}\oplus\mathbb{Z}_{2}$ & $(2, 4, 6)$ \\
$Z_{13}$ & $x^{6}+xy^{3}+z^{2}$ & $(3, 5, 9; 18)$ & $(3, 3, 5)$ & $\mathbb{Z}_{6}$ & $(2, 4, 7)$ \\
$W_{12}$ & $x^{5}+y^{4}+z^{2}$ & $(4, 5, 10; 20)$ & $(2, 5, 5)$ & $\mathbb{Z}_{5}$ & $(2, 5, 5)$ \\
$W_{13}$ & $x^{4}y+y^{4}+z^{2}$ & $(3, 4, 8; 16)$ & $(3, 4, 4)$ & $\mathbb{Z}_{8}$ & $(2, 5, 6)$ \\
$Q_{10}$ & $x^{4}+y^{3}+xz^{2}$ & $(6, 8, 9; 24)$ & $(2, 3, 9)$ & $\mathbb{Z}_{3}$ & $(3, 3, 4)$ \\
$Q_{11}$ & $x^{3}y+y^{3}+xz^{2}$ & $(4, 6, 7; 18)$ & $(2, 4, 7)$ & $\mathbb{Z}_{2}\oplus\mathbb{Z}_{3}$ & $(3, 3, 5)$ \\
$Q_{12}$ & $x^{5}+y^{3}+xz^{2}$ & $(3, 5, 6; 15)$ & $(3, 3, 6)$ & $\mathbb{Z}_{3}\oplus\mathbb{Z}_{3}$ & $(3, 3, 6)$ \\
$S_{11}$ & $x^{4}+y^{2}z+xz^{2}$ & $(4, 5, 6; 16)$ & $(2, 5, 6)$ & $\mathbb{Z}_{8}$ & $(3, 4, 4)$ \\
$S_{12}$ & $x^{3}y+y^{2}z+xz^{2}$ & $(3, 4, 5; 13)$ & $(3, 4, 5)$ & $\mathbb{Z}_{13}$ & $(3, 4, 5)$ \\
$U_{12}$ & $x^{4}+y^{3}+z^{3}$ & $(3, 4, 4; 12)$ & $(4, 4, 4)$ & $\mathbb{Z}_{4}\oplus\mathbb{Z}_{4}$ & $(4, 4, 4)$ \\
\hline
\end{tabular}
\caption{Arnold unimodal singularities and their associated invariants (\cite[p.~135]{Hikami11}).}
\end{table}

These singularities exhibit an intriguing duality structure, known as Arnold's strange duality. The duality means that a singularity $X$ and its dual 
$X^*$ satisfy the property that the Dolgachev number of $X$ coming from the resolution of the singularities coincides with the Gabrielov number of $X^*$ pertaining to the deformation of the singularities, and vise versa (\cite{AGLV98}). For instance, $E_{13}$ and $Z_{11}$ form a dual pair, while $E_{12}$ is self dual. 

For this family of singularities, one knows (\cite{OW71}) that  the corresponding Seifert invariant can be simplified to $(0;-1; (p_1,1), (p_2,1), (p_3,1))$ with the triple $(p_1, p_2, p_3)$ precisely the Dolgachev number of the singularities. Consequently, each Arnold unimodal singularity $X$ uniquely determines a Seifert manifold $Y$. In other words, the topology of $Y$ is completely characterized by the Dolgachev number of $X$.


\subsection{Plumbed Seifert manifolds}
\label{ch2.3}

Every Seifert manifold of the type $Y(0;b_0; (p_1,q_1),(p_2,q_2),(p_3,q_3))$ admits a representation by a star-shaped plumbing graph $\Gamma$.
 The weight of the central vertex is $b_0$.
Each of the three legs consists of a linear chain of vertices. The vertex weights are determined by the  Hirzebruch--Jung continued fraction expansion of $-\frac{p_j}{q_j}$ ($j=1,2,3$):
\[
-\frac{p_j}{q_j} = a_{j,1} - \frac{1}{a_{j,2} - \frac{1}{a_{j,3} - \cdots}} \text{ with } a_{j,k} \geq 2,
\]
usually denoted by $-\frac{p_j}{q_j} = a_{j,1}, a_{j,2}, \cdots a_{j,m_j}$. 

From this plumbing graph $\Gamma$ with $L$ vertices, one defines an $L\times L$ adjacency matrix $M$ with entries
\[
M_{uv}
=
\begin{cases}
w_v, & u=v,\\
1, & u\neq v \text{ and } u,v \text{ are adjacent},\\
0, & \text{otherwise},
\end{cases}
\]
where $w_v$ denotes the weight of vertex $v$.
The first homology group of the manifold is isomorphic to the cokernel of the adjacency matrix $M$:
\[
H_1(Y;\mathbb{Z}) \cong \text{coker}(M) = \mathbb{Z}^L / M\mathbb{Z}^L.
\]
Consequently, the {order} of the homology group is given by  $|H_1(Y,\mathbb{Z})| = |det M|$. For the Seifert manifolds associated with unimodal singularities, the first homology group is a finite Abelian group.
On this finite group, there exists a non-degenerate symmetric bilinear form called {the linking pairing \cite{Kawauchi80}:}
\[
\operatorname{lk}_Y : H_1(Y,\mathbb{Z}) \times H_1(Y,\mathbb{Z}) \to \mathbb{Q}/\mathbb{Z}.
\]
The linking pairing for the manifold we consider can be calculated using the adjacency matrix:
\[
\operatorname{lk}_Y ([\vec{x}],[\vec{y}]) = -\vec{x}^T M^{-1} \vec{y} \mod \mathbb{Z},
\]
for the homology class represented by $\vec{x}$ and $\vec{y}$.
As Hikami observed in \cite{Hikami08}, if the singularities $X$ and $X^*$ are dual in the Arnold sense, then the linking pairings of their corresponding Seifert manifolds $Y$ and $Y^*$ are isomorphic up to a sign
\[
\operatorname{lk}_Y\cong-\operatorname{lk}_{Y^*},
\]
which illustrates the duality relationship in terms of linking pairing.  The topological invariants of the Seifert manifolds associated with Arnold unimodal singularities are summarized in Table 2.


\begin{table}[htbp]
\renewcommand{\arraystretch}{1.4}
\centering
\label{tab:topological-invariants}
\begin{tabular}{cccc}
\toprule
manifold & $H_1(Y; \mathbb{Z})$ & Linking Pairing $\operatorname{lk}_Y$ & Chern-Simons invariant $\text{CS}$ (mod 1) \\
\midrule
$E_{12}$ & $0$ & $\varnothing$ & $ \tfrac{25}{168},\ -\tfrac{49}{168}$ \\
$E_{13}$ & $\mathbb{Z}_2$ & $\left( \frac{1}{2} \right)$ & $ \tfrac{9}{80},\ \tfrac{49}{80}$ \\
$E_{14}$ & $\mathbb{Z}_3$ & $\left( \frac{2}{3} \right)$ & $\displaystyle \tfrac{1}{12},\ \tfrac{25}{48}$ \\
$Z_{11}$ & $\mathbb{Z}_2$ & $\left( \frac{1}{2} \right)$ & $\displaystyle \tfrac{25}{96},\ \tfrac{73}{96}$ \\
$Z_{12}$ & $\mathbb{Z}_2 \oplus \mathbb{Z}_2$ & $\left( \begin{array}{cc} 0 & \frac{1}{2} \\ \frac{1}{2} & 0 \end{array} \right)$ & $\displaystyle \tfrac{3}{16},\ \tfrac{11}{16}$ \\
$Z_{13}$ & $\mathbb{Z}_6$ & $\left( \frac{5}{6} \right)$ & $\displaystyle \tfrac{2}{15},\ \tfrac{11}{15}$ \\
$W_{12}$ & $\mathbb{Z}_5$ & $\left( \frac{4}{5} \right)$ & $\displaystyle \tfrac{1}{2},\ \tfrac{9}{40}$ \\
$W_{13}$ & $\mathbb{Z}_8$ & $\left( \frac{7}{8} \right)$ & $\displaystyle \tfrac{1}{6},\ \tfrac{13}{24}$ \\
$Q_{10}$ & $\mathbb{Z}_3$ & $\left( \frac{1}{3} \right)$ & $\displaystyle \tfrac{49}{72},\ -\tfrac{5}{24}$ \\
$Q_{11}$ & $\mathbb{Z}_2 \oplus \mathbb{Z}_3$ & $\left( \begin{array}{cc} \frac{1}{2} & 0 \\ 0 & \frac{1}{3} \end{array} \right)$ & $\displaystyle -\tfrac{19}{72},\ \tfrac{79}{72}$ \\
$Q_{12}$ & $\mathbb{Z}_3 \oplus \mathbb{Z}_3$ & $\left( \begin{array}{cc} \frac{1}{3} & 0 \\ 0 & \frac{2}{3} \end{array} \right)$ & $\displaystyle -\tfrac{5}{36},\ \tfrac{57}{36}$ \\
$S_{11}$ & $\mathbb{Z}_8$ & $\left( \frac{5}{8} \right)$ & $\displaystyle \tfrac{7}{10},\ \tfrac{19}{30},\ \tfrac{3}{10}$ \\
$S_{12}$ & $\mathbb{Z}_{13}$ & $\left( \frac{5}{13} \right)$ & $\displaystyle \tfrac{35}{312},\ \tfrac{37}{312}$ \\
$U_{12}$ & $\mathbb{Z}_4 \oplus \mathbb{Z}_4$ & $\left( \begin{array}{cc} \frac{1}{2} & \frac{1}{4} \\ \frac{1}{4} & 0 \end{array} \right)$ & $\displaystyle \tfrac{9}{16},\ \tfrac{1}{4}$ \\
\bottomrule
\end{tabular}
\caption{Topological invariants of Seifert manifolds associated with unimodal singularity (\cite[p.~135]{Hikami11})}
\end{table}


\section{WRT invariants and GPPV invariants}


For a closed, oriented $3$-manifold $Y$, Gukov, Pei, Putrov, and Vafa (\cite{GPPV20}) introduced a family of $q$-series invariants $\widehat{Z}_a(Y;q)$ called homological blocks, or GPPV invariants named after these authors. Here $q=e^{2\pi i\tau}$ with $\tau\in\mathbb H$ the upper half-{plane}, so that $|q|<1$. The label $a$ is associated with abelian flat $SU(2)$ connections. Through the linking pairing, the label set can be written as $\operatorname{Tor}H_1(Y;\mathbb Z)/\mathbb Z_2$, where the Weyl group $\mathbb Z_2$-action identifies $a$ with $-a$. The homological blocks are defined for $|q|<1$ and satisfy
\[
\widehat{Z}_a(Y;q) \in 2^{-c} q^{\Delta_a} \mathbb{Z}[[q]],
\]
with $\Delta_a\in\mathbb Q$ and $c\in\mathbb Z_{+}$ some constants. 
From the viewpoint of physics (\cite{GPPV20}), each homological block is expected to arise as the graded Euler characteristic of a doubly graded homological invariant $\mathcal H_a^{i,j}(Y)$:
\[
\widehat{Z}_a(Y;q) = \sum_{i,j} q^i (-1)^j \dim \mathcal{H}_a^{i,j}(Y).
\]
This categorified perspective is closely related to another central feature of the GPPV framework: the homological blocks are expected to serve as the basic building blocks from which the WRT invariants are conjecturally reconstructed by taking radial limits at roots of unity.
The Witten--Reshetikhin--Turaev (WRT for brevity) invariant $Z_{SU(2)_k}(Y)$ is the quantum invariant of three-manifold whose definition is motivated by Witten's $SU(2)$ Chern--Simons path integral (\cite{Witten89}) developed in 1989. Reshetikhin and Turaev (\cite{RT91}) gave a rigorous construction using quantum groups and surgery in 1991. 
In the following we will use $Z_{\mathrm{CS}}(Y;k)$ for the level $k$ $SU(2)$ WRT invariant of the $3$-manifold $Y$, which is denoted by $Z_{SU(2)_k}(Y)$ in \cite{GPPV20} and corresponds to $\tau_k(Y)/\tau_k(S^2\times S^1)$ in Hikami's notation (\cite{Hikami11}).
Later it was conjectured that the WRT invariant can be recovered from the radial limits of the homological blocks (\cite{GPV17}, \cite{GPPV20}(Conjecture 2.1), and \cite{GM21} (Conjecture 3.1)). This conjectural relation has since been verified for several classes of plumbed three-manifolds ({see e.g.,  \cite{MM22}}). 
In the normalization of Gukov--Pei--Putrov--Vafa(\cite{GPPV20}), the conjecture takes the form                 
\begin{equation}
    {Z_{\mathrm{CS}}(Y;k)}
=
(i\sqrt{2k})^{{b_1(Y)}-1}
\sum_{a,b}
e^{2\pi i k\,\operatorname{lk}(a,a)}
S_{ab}
\lim_{\substack{q\to e^{2\pi i/k}\\ |q|<1}}
\widehat{Z}_b(Y;q).\label{CONJ}
\end{equation}
Here $a,b$ run over $\operatorname{Tor}H_1(Y;\mathbb Z)/\mathbb Z_2$, $\operatorname{lk}$ denotes the linking pairing on $Y$, and 
$$S_{ab}=
\frac{
e^{2\pi i\,\operatorname{lk}(a,b)}
+
e^{-2\pi i\,\operatorname{lk}(a,b)}
}{
|W_a|\sqrt{|H_1(Y;\mathbb Z)|}
},$$
with
$W_a=\operatorname{Stab}_{\mathbb Z_2}(a).$
For a three-manifold $Y(\Gamma)$ obtained from a negative definite plumbing graph $\Gamma$, the homological blocks admit an explicit combinatorial expression (\cite{GPPV20, GM21}). Let $V$ be the set of vertices with $L=|V|$, and $M$ be the plumbing matrix. let $w_v$ be the weight of the vertex $v$, and $\deg(v)$ be its degree. Then
\begin{equation}
    \widehat{Z}_b(Y(\Gamma);q) = q^{-\frac{3L + \sum_v w_v}{4}} \cdot \operatorname{v.p.} \int_{|z_v|=1} \prod_v \frac{dz_v}{2\pi i z_v} (z_v - z_v^{-1})^{2-\deg(v)} \cdot \Theta_b^{-M}(z),\label{GPPV}
\end{equation}
with
\[
\Theta_b^{-M}(z) = \sum_{\ell \in {2M\mathbb{Z}^L + b}} q^{-\frac{(\ell, M^{-1}\ell)}{4}} \prod_v z_v^{\ell_v}.
\]

In the explicit computations that follow, the homological blocks will often be expressed as finite linear combinations of false theta series. For a positive integer $P$ and a residue class $r$ modulo $2P$, the false theta series is defined to be
\[
\widetilde{\Psi}_P^{(r)}(q) = \sum_{n=0}^{\infty} \psi_{2P}^{(r)}(n) q^{\frac{n^2}{4P}}, \qquad |q|<1,
\]
where $\psi_{2P}^{(r)}(n)$ is an odd function of period $2P$ given by
\[
\psi_{2P}^{(r)}(n) =
\begin{cases}
1, & n \equiv r \pmod{2P}, \\
-1, & n \equiv -r \pmod{2P}, \\
0, & \text{otherwise}.
\end{cases}
\]


\section{GPPV invariants for the unimodal singularities}

We now apply the {formula \eqref{GPPV}} for the GPPV invariant to the $14$ Seifert manifolds associated with Arnold's unimodal singularities. 

\subsection{Case study: $E_{14}(3,3,4)$}

As an illustrative example, we first present the detailed calculations for $E_{14}$, followed by the results for the entire family. 

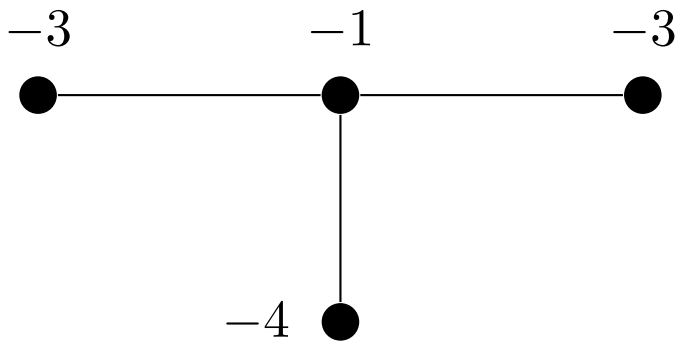
\begin{figure}[htbp]
\centering
\begin{tikzpicture}[
    scale=1,
    vertex/.style={circle, fill=black, inner sep=2.5pt}
]
    \node[vertex] (v1) at (-2,0) {};
    \node[vertex] (v0) at (0,0) {};
    \node[vertex] (v2) at (2,0) {};
    \node[vertex] (v3) at (0,-1.5) {};

    \draw (v1) -- (v0) -- (v2);
    \draw (v0) -- (v3);

    \node[above=5pt] at (v1) {$-3$};
    \node[above=5pt] at (v0) {$-1$};
    \node[above=5pt] at (v2) {$-3$};
    \node[left=6pt] at (v3) {$-4$};
\end{tikzpicture}
\caption{The plumbing graph of $E_{14}$.}
\label{fig:E14-plumbing}
\end{figure}

The Dolgachev number of $E_{14}$ is $(3,3,4)$, and the corresponding Seifert manifold
$$Y=Y(0;-1;(3,1),(3,1),(4,1))$$
has first homology group $H_1(Y;\mathbb{Z})\cong\mathbb{Z}_3$. Its plumbing graph is shown in {Figure \ref{fig:E14-plumbing}}.
To compute the $q$-series invariants $\hat{Z}_a(q)$, we first write down the adjacency matrix
$M=\begin{pmatrix}
   -1 & 1 & 1 & 1 \\
   1 & -3 & 0 & 0 \\
   1 & 0 & -3 & 0 \\
   1 & 0 & 0 & -4 
 \end{pmatrix}$. As discussed in Section \ref{ch2.3}, the first homology group is isomorphic to the cokernel of this matrix $$H_1(Y;\mathbb{Z})\cong\operatorname{Coker}(M)=\mathbb{Z}^4/M\mathbb{Z}^4=<(0,0,0,0),(0,0,1,0),(0,0,2,0)>=\mathbb{Z}_3.$$ Taking into account the Weyl group action, we obtain the following parameter spaces:
 \[
 \begin{aligned}
 a\in &\operatorname{Coker}(M)/\mathbb{Z}_2=<(0,0,0,0),(0,0,1,0)>,\\
 b\in &{(2\operatorname{Coker}(M)+\delta)/\mathbb{Z}_2}=<(1,-1,-1,-1),(1,-1,1,-1)>.
\end{aligned}
\]
{Here the correspondence between the two label sets is given by
the affine identification
\[
b=2a+\delta,
\qquad
\delta=(1,-1,-1,-1),
\]
which follows from the identification between
$\operatorname{Spin}^c$ structures and
$H_1(M_3;\mathbb Z)$ for plumbed manifolds
\cite[Section~4.5]{GM21}.}
The corresponding $S$-matrix elements are computed as $S_{ab}=\frac{1}{\sqrt{3}}\begin{pmatrix}   1 & 1 \\   2 & -1 \end{pmatrix}$.
The $q$-series invariants $\hat{Z}_a(q)$ are then given by 
\[
\begin{aligned}
\hat{Z}_{(1,-1,-1,-1)}(q)&=q^{-\frac{1}{48}}\sum_{t\geq0}(q^{\frac{(24t+1)^2}{48}}-q^{\frac{(24t+7)^2}{48}}
 +q^{\frac{(24t+17)^2}{48}}-q^{\frac{(24t+23)^2}{48}})=q^{-\frac{1}{48}}\widetilde{\Psi}_{12}^{(1)-(7)};\\
\hat{Z}_{(1,-1,1,-1)}(q)&=q^{-\frac{1}{48}}\sum_{t\geq0}(-q^{\frac{(24t+9)^2}{48}}+q^{\frac{(24t+15)^2}{48}})
=-q^{-\frac{1}{48}}\widetilde{\Psi}_{12}^{(9)}.
\end{aligned}
\]
{As in \ref{CONJ}}, we combine these two homological blocks by the weighted \(S\)-transform determined by the linking pairing. For the sector \(a=(0,0,0,0)\), this gives
\[
\begin{aligned}
&{\frac{1}{2}}\cdot\frac{1}{\sqrt3}
\left(
q^{-\frac{1}{48}}\widetilde{\Psi}_{12}^{(1)-(7)}(q)
\right)
+
\frac{1}{\sqrt3}
\left(
-q^{-\frac{1}{48}}\widetilde{\Psi}_{12}^{(9)}(q)
\right) \\
\qquad =&
\frac{q^{-\frac{1}{48}}}{2\sqrt3}
\widetilde{\Psi}_{12}^{(1)-(7)-2(9)}(q).
\end{aligned}
\]
For the sector \(a=(0,0,1,0)\), we obtain
\[
\begin{aligned}
&{\frac{1}{2}}\cdot\frac{2}{\sqrt3}
\left(
q^{-\frac{1}{48}}\widetilde{\Psi}_{12}^{(1)-(7)}(q)
\right)
-
\frac{1}{\sqrt3}
\left(
-q^{-\frac{1}{48}}\widetilde{\Psi}_{12}^{(9)}(q)
\right) \\
\qquad =&
\frac{q^{-\frac{1}{48}}}{\sqrt3}
\widetilde{\Psi}_{12}^{(1)-(7)+(9)}(q).
\end{aligned}
\]
Note that the factor $\frac{1}{2}$ in the first term is due to Weyl group action.

Since \(\operatorname{lk}((0,0,1,0),(0,0,1,0))=2/3\), this confirms the conjecture \ref{CONJ}
\[
\begin{aligned}
{Z_{\mathrm{CS}}(E_{14};k)}
&=
(i\sqrt{2k})^{-1}
\left[
\frac{q^{-\frac{1}{48}}}{2\sqrt3}
\widetilde{\Psi}_{12}^{(1)-(7)-2(9)}(q)
+
e^{\frac{4\pi i k}{3}}
\frac{q^{-\frac{1}{48}}}{\sqrt3}
\widetilde{\Psi}_{12}^{(1)-(7)+(9)}(q)
\right]_{q\to e^{2\pi i/k}}\\
&=
\frac{1}{2i\sqrt{6k}}
q^{-\frac{1}{48}}
\left(
\widetilde{\Psi}_{12}^{(1)-(7)-2(9)}(q)
+
2e^{\frac{4\pi i k}{3}}
\widetilde{\Psi}_{12}^{(1)-(7)+(9)}(q)
\right)\bigg|_{q\to e^{2\pi i/k}}.
\end{aligned}
\]
Having established the computational procedure for $E_{14}$, we will present the $\hat{Z}_a(q)$ invariants for all 
$14$ Seifert manifolds associated with Arnold's unimodal singularities in Section~$6$.

\subsection{An observation about the period of the GPPV false theta series}

We notice a formula about the period appearing in the GPPV
\(q\)-series for the fourteen unimodal singularities. The period considered here refers to that of the periodic coefficient functions in the false theta series
\[
\widetilde{\Psi}_{P}^{(r)}(q)
=
\sum_{n\ge 0}
\psi_{2P}^{(r)}(n)q^{\frac{n^2}{4P}}.
\]

\begin{proposition*}[Period of the false theta series]
Let
\[
Y=Y(0;-1;(p_1,1),(p_2,1),(p_3,1))
\]
be one of the three-fibered Seifert manifolds considered above, and let \(M\)
also denote its plumbing matrix. Then the period of the false theta series obtained from the
GPPV plumbing formula is determined by
\[
P
=
\frac{
|\det M|\operatorname{lcm}(p_1,p_2,p_3)^2
}{
p_1p_2p_3
}
\]
in the sense that the corresponding periodic coefficient functions are of the
form \(\psi_{2P}^{(r)}\).
\end{proposition*}

This accounts for the extra multipliers observed in the unimodal examples. For
instance, the GPPV false theta period for \(Q_{11}\) is governed by
\(3\operatorname{lcm}(p_1,p_2,p_3)\), while the corresponding period in its
Arnold dual example is governed by \(2\operatorname{lcm}(p_1,p_2,p_3)\). Similarly,
the examples \(S_{11}\) and \(W_{13}\) exhibit multipliers \(4\) and \(2\),
respectively, and the self-dual example \(S_{12}\) exhibits the multiplier \(13\).
These numbers are determined by the same finite quadratic data which appear in
the linking pairing, since
\[
\operatorname{lk}_Y([\vec x],[\vec y])
=
-\vec x^{T}M^{-1}\vec y
\mod \mathbb Z.
\]
Thus the extra period multiplier is naturally associated with the finite
quadratic module
\[
\bigl(H_1(Y;\mathbb Z),\operatorname{lk}_Y\bigr),
\]
and is consistent with Hikami's linking-pairing decomposition of the WRT
invariant.

\section{Going from GPPV to WRT}


We now turn to the relationship between the GPPV invariant and the WRT invariant in the \(E_{14}\) case. The purpose of this comparison is to show that the false theta series obtained from the homological blocks reproduce the two linking-pairing sectors in the WRT invariant. 

To compare this with Hikami's computations (\cite{Hikami11}), we use the same normalizations
\[
{Z_{\mathrm{CS}}(Y;N-2)}
=
\frac{\tau_N(Y)}{\tau_N(S^2\times S^1)},
\qquad
\tau_N(S^2\times S^1)
=
\sqrt{\frac N2}\frac{1}{\sin(\pi/N)}.
\]
Therefore in this case the confirmed conjecture \ref{CONJ} gives
\[
\begin{aligned}
\tau_N(E_{14})
&=
\sqrt{\frac N2}\frac{1}{\sin(\pi/N)}
\cdot
\frac{1}{2i\sqrt{6N}}
e^{-\frac{2\pi i}{48N}}
\left(
\widetilde{\Psi}_{12}^{(1)-(7)-2(9)}(q)
+
2e^{\frac{4\pi iN}{3}}
\widetilde{\Psi}_{12}^{(1)-(7)+(9)}(q)
\right)
\bigg|_{q\to e^{2\pi i/N}}\\
&=
\frac{1}{4\sqrt3\,i\sin(\pi/N)}
e^{-\frac{2\pi i}{48N}}
\left(
\widetilde{\Psi}_{12}^{(1)-(7)-2(9)}(q)
+
2e^{\frac{4\pi iN}{3}}
\widetilde{\Psi}_{12}^{(1)-(7)+(9)}(q)
\right)
\bigg|_{q\to e^{2\pi i/N}}.
\end{aligned}
\]

Hikami's formula (\cite{Hikami11}, \S 4.2.4) for the same Seifert manifold is
\[
e^{-\frac{25\pi i}{24N}}
\left(e^{\frac{2\pi i}{N}}-1\right)
\tau_N(E_{14})
=
\frac{1}{2\sqrt3}
\left(
\widetilde{\Psi}_{12}^{(1)-(7)-2(9)}(-1/N)
+
2e^{\frac{2\pi iN}{3}}
\widetilde{\Psi}_{12}^{(1)-(7)+(9)}(-1/N)
\right).
\]
Using
\[
e^{\frac{2\pi i}{N}}-1
=
2i e^{\frac{\pi i}{N}}\sin(\pi/N),
\]
this can be rewritten as
\[
\begin{aligned}
\tau_N(E_{14})
&=
\frac{1}{4\sqrt3\,i\sin(\pi/N)}
e^{\frac{25\pi i}{24N}-\frac{\pi i}{N}}
\left(
\widetilde{\Psi}_{12}^{(1)-(7)-2(9)}(-1/N)
+
2e^{\frac{2\pi iN}{3}}
\widetilde{\Psi}_{12}^{(1)-(7)+(9)}(-1/N)
\right)\\
&=
\frac{1}{4\sqrt3\,i\sin(\pi/N)}
e^{\frac{2\pi i}{48N}}
\left(
\widetilde{\Psi}_{12}^{(1)-(7)-2(9)}(-1/N)
+
2e^{\frac{2\pi iN}{3}}
\widetilde{\Psi}_{12}^{(1)-(7)+(9)}(-1/N)
\right).
\end{aligned}
\]
Thus the same false theta series combinations occur in both formulas. The remaining differences are due to conventions: the GPPV radial limit above uses \(q\to e^{2\pi i/N}\), whereas Hikami's formula is written using the Eichler integral evaluated at \(-1/N\), corresponding to \(q=e^{-2\pi i/N}\). Accordingly, the phase \(e^{4\pi iN/3}\) in the GPPV convention corresponds to the opposite linking or orientation convention in Hikami's expression. 

The same observation applies 
to all the fourteen unimodal singularities: after converting from \(\tau_N\) to the normalized Chern--Simons partition function and fixing \(q\) to be $e^{-2\pi i/N}$ and reversing the orientation, the false theta series combinations appearing in the GPPV formula match the linking-pairing decomposition of the WRT invariants as appeared in \cite{Hikami11} where Hikami has already computed WRT invariants for all the Arnold unimodal singularities.




\section{Modularity and asymptotics of the GPPV invariants}

The modular transformation properties of GPPV invariants are relevant to their analytic structure. Gukov, Pei, Putrov, and Vafa (\cite{GPPV20}) anticipated that the modular transformation law of $\widehat{Z}_a$ differs essentially from that of the classical WRT invariant, containing an integral remainder term. For Seifert fibered homology spheres, explicit transformation formulas under $\tau \mapsto -1/\tau$ have been established (\cite{MT24}), and the radial limit conjecture was earlier proved by \cite{AM22}.

GPPV invariants can be expressed as finite linear combinations of partial theta series, i.e., series summed over positive integers only. The resurgence analysis was carried out by Han, Li, Sauzin, and Sun (\cite{HLSS23}) for series of the form 
\[
\Theta(\tau) = \sum_{n>0} f(n) e^{\mathrm{i}\pi n^2\tau/2P},
\]
where $f$ is a $2P$-periodic function. The results include the following:
\begin{itemize}
    \item When the mean value $\langle f \rangle = 0$, the asymptotic behavior of $\Theta$ as $\tau \to 0$ non-tangentially is governed by the formal series
    \[
    \widetilde\Theta(\tau) = \sum_{p\ge 0} \frac{1}{p!} L(-2p,f) \left(\frac{\pi i}{2P}\right)^p \tau^p
    \]
    (\cite{HLSS23}, Theorem 2);
    \item This formal series is resurgent, and its Borel transform possesses singularities at $\xi_n = \mathrm{i}\pi n^2/2P$;
    \item These singularities give rise to exponentially small contributions of the form $\tau^{-1/2}e^{-\xi_n/\tau}$, whose coefficients are determined by the discrete Fourier transform of $f$ (\cite{HLSS23}, (5.5)).
\end{itemize}
Their results imply the following paradigm:
\[
\text{(quantum) modularity} = \text{Stokes phenomenon} + \text{discrete Fourier transform}.
\]

We now apply the resurgence framework of Han, Li, Sauzin, and Sun
(\cite{HLSS23}) to the false theta series appearing in the 
Chern--Simons partition functions. For each of the fourteen examples concerned
here, the homological blocks computed from the GPPV formula are finite linear
combinations of false theta series, and the formula \ref{CONJ} 
expresses \(Z_{CS}\) as a finite linear combination of their radial limits. 
Applying the HLSS asymptotic expansion componentwise and evaluating the Stokes
coefficients by the discrete Fourier transform, we obtain the following
Gevrey-\(1\) expansion for \(E_{14}\) as \(\tau\to 0\) non-tangentially in
\(\mathbb H\), where \(q=e^{2\pi i\tau}\). 
\[
\begin{aligned}
Z_{\mathrm{CS}}(E_{14};k)
\sim_1\,
\frac{1}{2i\sqrt{6k}}q^{-\frac{1}{48}}
\Biggl[
&\Biggl(
\sum_{p=0}^{\infty}
\frac{1}{p!}
L\bigl(-2p,\psi_{24}^{(1)-(7)-2(9)}\bigr)
\bigl(\tfrac{\pi i\tau}{24}\bigr)^p \\
&\quad
-
\bigl(\tfrac{i}{\tau}\bigr)^{\frac{1}{2}}
\sum_{n=1}^{\infty}
\frac{i}{2\sqrt{3}}\,
\mathrm{e}^{-\frac{\pi i n^2}{24\tau}}
\Bigl(
-\psi_{24}^{(1)-(5)-(7)+(11)}
+\sqrt{2}\psi_{24}^{(2)+(10)}
-4\psi_{24}^{(3)+(9)}
\Bigr)(n)
\Biggr) \\
&\quad
+
2\mathrm{e}^{\frac{4\pi i k}{3}}
\Biggl(
\sum_{p=0}^{\infty}
\frac{1}{p!}
L\bigl(-2p,\psi_{24}^{(1)-(7)+(9)}\bigr)
\bigl(\tfrac{\pi i\tau}{24}\bigr)^p \\
&\quad
-
\bigl(\tfrac{i}{\tau}\bigr)^{\frac{1}{2}}
\sum_{n=1}^{\infty}
\frac{-\sqrt{3}i}{2}\,
\mathrm{e}^{-\frac{\pi i n^2}{24\tau}}
\Bigl(
\psi_{24}^{(3)+(9)}
+\sqrt{2}\psi_{24}^{(6)}
\Bigr)(n)
\Biggr)
\Biggr].
\end{aligned}
\]
The remaining thirteen cases are treated in the same way, and the results are listed below.

To describe the quantum modular structure underlying the preceding computations for $E_{14}$, we introduce the following notation. Let $\vec{\psi}$ denote the following column vector of periodic functions:
\[
\vec{\psi} := \left(\psi_{24}^{(1)-(7)},\, \psi_{24}^{(2)+(10)},\, \psi_{24}^{(3)},\, \psi_{24}^{(5)-(11)},\, \psi_{24}^{(6)},\, \psi_{24}^{(9)}\right)^{\mathrm{T}},
\]
where each basic function $\psi_{2P}^{(a)}$ is the odd $2P$-periodic function defined in (2.2). Define the six-component vector $\vec{\Theta}(\tau)$ by
\[
\vec{\Theta}(\tau) := \left(\widetilde{\Psi}_{12}^{(1)-(7)},\, \widetilde{\Psi}_{12}^{(2)+(10)},\, \widetilde{\Psi}_{12}^{(3)},\, \widetilde{\Psi}_{12}^{(5)-(11)},\, \widetilde{\Psi}_{12}^{(6)},\, \widetilde{\Psi}_{12}^{(9)}\right)^{\mathrm{T}}.
\]
The Stokes relation (\cite{HLSS23}, (5.13)) then gives the exact identity
\[
\vec{\Theta}(\tau)
=
\vec{\Theta}^{\mathrm{med}}(\tau)
-
\left(\frac{i}{\tau}\right)^{1/2}
\sum_{n=1}^{\infty}
e^{-\frac{\pi i n^2}{24\tau}}\,
(\mathcal{S}\vec{\psi})(n),
\]
where $\vec{\Theta}^{\mathrm{med}}(\tau)$ denotes the column vector of median sums associated with the corresponding formal power series in the sense of \cite[Theorem~2]{HLSS23}. The matrix $\mathcal S$ appearing in the Stokes contribution is
\[
\mathcal{S}
={\frac{i}{2\sqrt{3}}\,}
\begin{pmatrix}
1 & -\sqrt{2} & -2 & -1 & -2\sqrt{2} & -2\\
-\sqrt{2} & 0 & -2\sqrt{2} & -\sqrt{2} & 0 & 2\sqrt{2}\\
-1 & -\sqrt{2} & -1 & 1 & \sqrt{2} & -1\\
-1 & -\sqrt{2} & 2 & 1 & -2\sqrt{2} & 2\\
-\sqrt{2} & 0 & \sqrt{2} & -\sqrt{2} & 0 & -\sqrt{2}\\
-1 & \sqrt{2} & -1 & 1 & -\sqrt{2} & -1
\end{pmatrix}.
\]
Thus, in the sense of \cite[Theorem~2]{HLSS23}, the six components of $\vec{\Theta}(\tau)$ exhibit vector-valued quantum modular behavior, and the matrix $\mathcal S$ governs the mixing of components in the Stokes corrections. This decomposition follows the structure established in \cite{HLSS23}: the first term is the median-summed contribution, while the second term collects the exponentially small Stokes corrections.
In the expression for $Z_{CS}(E_{14})$ given above, the formal power series in $\tau$ corresponds to the median sum $\Theta^+$ of \cite[Theorem~2]{HLSS23}. The exponentially small terms $\tau^{-1/2}e^{-\pi i n^2/(24\tau)}$ arise from the Stokes phenomenon at the singularities $\xi_n = i\pi n^2/24$, as described in \cite{HLSS23} (5.5). Omitting the overall factor $\frac{1}{2i\sqrt{2k}}q^{-\frac{1}{48}}$ and taking the non-tangential limit
$\tau\to 1/k$ from the upper half-plane, the asymptotic expansion of the
remaining part becomes
\[
\begin{aligned}
&\frac{1}{\sqrt{3k}} \sum_{p=0}^{\infty} \frac{1}{p!} L\left(-2p, \psi_{24}^{(1)-(7)+2(9)}\right) \left( \frac{\pi i}{24k} \right)^p \\
&+ \frac{2}{\sqrt{3k}} e^{\frac{2}{3}\cdot 2\pi i k} \sum_{p=0}^{\infty} \frac{1}{p!} L\left(-2p, \psi_{24}^{(1)-(7)+(9)}\right) \left( \frac{\pi i}{24k} \right)^p \\
&+ 0 \cdot e^{-\frac{1}{48} \cdot 2\pi i k} - \frac{2\sqrt{2}i^{\frac{3}{2}}}{3} e^{-\frac{1}{12} \cdot 2\pi i k} + \frac{2i^{\frac{3}{2}}}{3} e^{-\frac{3}{16} \cdot 2\pi i k} - i^{\frac{3}{2}} e^{-\frac{25}{48} \cdot 2\pi i k}
\end{aligned}
\]
Following the classification of flat connections on Seifert manifolds (see, e.g., {\cite{GMP16} (p6), the table in \cite{GPPV20}}), the transseries for $E_{14}$ {contains:}
\begin{itemize}
    \item A perturbative series around the trivial flat connection ($\mathrm{CS}=0$) with $SU(2)$ stabilizer (\textbf{central} type);
    \item A series associated with an abelian flat connection ($\mathrm{CS}=2/3$) with $U(1)$ stabilizer (\textbf{abelian} type);
    \item A zero-coefficient exponential term $e^{-\pi i k/24}$ that corresponds to a non-abelian complex flat connection ($\mathrm{CS}=-1/48$) with $\mathbb{Z}_2$ stabilizer ({\bf non-abelian complex} type ). {The vanishing contribution is a consequence of the chosen integration contour/Stokes phenomenon as noted in \cite{AHLMSS25}};
     \item Three non-zero exponential terms with constant coefficients, corresponding to non-abelian real flat connections with $\mathrm{CS} = -1/12,\,-3/16,\,-25/48$ and $\mathbb{Z}_2$ stabilizer (\textbf{non-abelian real} type).
\end{itemize}
Arnold's strange duality has been introduced in \S2.2. For a dual pair of singularities $X$ and $X^*$ with associated Seifert manifolds $Y$ and $Y^*$, Hikami proved that the linking pairings satisfy  (\cite{Hikami11})
$$\operatorname{lk}_Y \cong -\operatorname{lk}_{Y^*},$$
thereby revealing the duality at the level of linking pairings within the WRT framework.

In this section, we examine the manifestation of this duality within the GPPV framework. For each dual pair $(Y, Y^*)$, we find that the Chern-Simons invariants of the abelian flat connections satisfy
\[
\mathrm{CS}(Y) \equiv -\mathrm{CS}(Y                            ^*) \pmod{\mathbb{Z}},
\]
Here $\mathrm{CS}(Y)$ is the set of the Chern-Simons invariants for the {\it central and abelian type} flat connections.
This phenomenon is consistent with the linking pairing sign reversal observed by Hikami and can be regarded as a natural counterpart of strange duality in the GPPV theory. However at present we know nothing about the pattern on the Chern-Simons invariants for the non-abelian flat connections. 

The explicit results are presented in tabular form below, and they are organized by manifold type.

{We should note that several cases were studied partially in the literature. These include
$E_{12}(2,3,7)$
(\cite[Sec.~3.5]{GMP16} and
\cite[Sec.~6.6]{CCFGH19}),
$E_{13}(2,4,5)$
(\cite[Table~9]{GM21}),
$E_{14}(3,3,4)$
(\cite[Sec.~3.4.1]{GPPV20} and
\cite[Table~9]{GM21}),
$Z_{11}(2,3,8)$
(\cite[Sec.~6.5]{CCFGH19}),
$Q_{10}(2,3,9)$
(\cite[Sec.~6.2]{CCFGH19}),
$W_{12}(2,5,5)$
(\cite[Appendix~B, Table~14]{CCFGH19}),
and $S_{12}(3,4,5)$
(\cite[Example~4.4]{GKS25}).}

\subsection{Self-dual cases. }
\subsubsection{{$E_{12}(2,3,7)$}}

For \(E_{12}\), 
the confirmed conjecture \ref{CONJ} reads as
\[
Z_{\mathrm{CS}}(E_{12};k)=\frac{1}{2i\sqrt{2k}}q^{\frac{83}{168}}\widetilde{\Psi}_{42}^{(1)-(13)-(29)+(41)}\bigg|_{q\to e^{2\pi i/k}}.
\] 
The associated quantum modular form has basis 
\[
\vec{\psi} := \begin{pmatrix}
                \psi_{84}^{(1)-(13)-(29)+(41)} \\
                \psi_{84}^{(5)+(19)+(23)+(37)}\\
                \psi_{84}^{(11)+(17)+(25)+(31)}
              \end{pmatrix}
\] 
and \({\mathcal{S}}\)-matrix 
\[
{\mathcal{S}=\frac{2i}{\sqrt{7}}}\begin{pmatrix}
\sin\tfrac{\pi}{7} & -\sin\tfrac{2\pi}{7} & -\sin\tfrac{3\pi}{7} \\
    -\sin\tfrac{2\pi}{7} & -\sin\tfrac{3\pi}{7} & \sin\tfrac{\pi}{7} \\
     -\sin\tfrac{3\pi}{7} & \sin\tfrac{\pi}{7} &  -\sin\tfrac{2\pi}{7}
  \end{pmatrix}. 
\]
Its asymptotic expansion is 
\[
\begin{aligned}
{Z_{\mathrm{CS}}(E_{12};k)}\sim&_1\frac{1}{2i\sqrt{2k}}q^{\frac{83}{168}}\Biggl[ \sum_{p=0}^{\infty}
\frac{1}{p!}L(-2p, \psi_{84}^{(1)-(13)-(29)+(41)})\bigl(\tfrac{\pi i\tau}{84}\bigr)^p \\
&\qquad -\bigl(\tfrac{i}{\tau}\bigr)^{\frac{1}{2}}\sum_{n=1}^{\infty}\tfrac{2i}{\sqrt{7}}\mathrm{e}^{-\frac{1}{\tau}\frac{\pi i n^2}{84}}
\bigl( \sin\tfrac{\pi}{7}\psi_{84}^{(1)-(13)-(29)+(41)}-\sin\tfrac{2\pi}{7}\psi_{84}^{(5)+(19)+(23)+(37)}\\
&\qquad -\cos\tfrac{\pi}{14}\psi_{84}^{(11)+(17)+(25)+(31)} \bigr) \Biggr], 
\end{aligned}
\]
 and the corresponding flat connections are listed in Table~\ref{tab:E12-flat} with omitted the overall factor $\frac{1}{2i\sqrt{2}}q^{\frac{53}{168}}$.
\begin{table}[h]
\centering
\caption{Transseries and classification of flat connections for $E_{12}$}
\label{tab:E12-flat}
\begin{tabular}{clclc}
 CS action & Stabilizer & Type & Transseries \\
 $0$ & $SU(2)$ & central & $\frac{1}{\sqrt{k}} \sum_{p=0}^{\infty} \frac{1}{p!} L\left(-2p,\, \psi_{84}^{(1)-(13)-(29)+(41)}\right) \left(\frac{\pi i }{84k}\right)^{p}$ 
 \\
 $-\frac{25}{168}$ & $\{\pm1\}$ & non-abelian, real & $\tfrac{4}{\sqrt{7}}\sin\frac{2\pi}{7}i^{\frac{3}{2}}  e^{-\frac{25}{168} 2\pi i k} $ 
 \\
 $-\frac{121}{168}$ & $\{\pm1\}$ & non-abelian, real & $\tfrac{4}{\sqrt{7}}\cos\frac{\pi}{14}i^{\frac{3}{2}}  e^{-\frac{121}{168} 2\pi i k} $ 
 \\
 $-\frac{1}{168}$ & $\{\pm1\}$ & non-abelian, complex & 0 
 \\
\end{tabular}
\end{table}

\subsubsection{{$Z_{12}(2,4,6)$}}
For \(Z_{12}\), 
the confirmed conjecture \ref{CONJ} reads as
\[
Z_{\mathrm{CS}}(Z_{12};k)=\frac{1}{2i\sqrt{2k}}q^{\frac{23}{48}}(1+\mathrm{e}^{\pi i k})\widetilde{\Psi}_{12}^{(1)-(5)-(7)+(11)}\bigg|_{q\to e^{2\pi i/k}}.
\]
The associated quantum modular form has basis 
\[
{\vec{\psi}
=\begin{pmatrix}
\psi_{24}^{(1)-(5)-(7)+(11)}\\
\psi_{24}^{2(3)+2(9)}
\end{pmatrix}.}
\]
and $\mathcal{S}$-matrix 
\[
\mathcal{S}=\frac{i}{\sqrt{3}}\begin{pmatrix}
             1 & -1  \\
             -2 & 1 
           \end{pmatrix}
\]
Its asymptotic expansion is 
\[
\begin{aligned}
Z_{\mathrm{CS}}(Z_{12};k)
\sim&_1\frac{1}{2i\sqrt{2k}}q^{\frac{23}{48}}(1+\mathrm{e}^{\pi i k})\Biggl[ \sum_{p=0}^{\infty}
\frac{1}{p!}L(-2p, \psi_{24}^{(1)-(5)-(7)+(11)})\bigl(\tfrac{\pi i\tau}{24}\bigr)^p \\
&\qquad -\bigl(\tfrac{i}{\tau}\bigr)^{\frac{1}{2}}\sum_{n=1}^{\infty}\tfrac{i}{\sqrt{3}}\mathrm{e}^{-\frac{1}{\tau}\frac{\pi i n^2}{24}}
\bigl( \psi_{24}^{(1)-(5)-(7)+(11)}-2\psi_{24}^{(3)+(9)} \bigr) \Biggr]
\end{aligned}
\]
 and the corresponding flat connections are listed in Table~\ref{tab:Z12-flat} with omitted the overall factor $\frac{1}{2i\sqrt{2}}q^{\frac{23}{48}}$.
\begin{table}[h]
\centering
\caption{Transseries and classification of flat connections for $Z_{12}$}
\label{tab:Z12-flat}
\begin{tabular}{clclc}
 CS action & Stabilizer & Type & Transseries \\
 $0$ & $SU(2)$ & central & $\frac{1}{\sqrt{k}} \sum_{p=0}^{\infty} \frac{1}{p!} L\left(-2p,\, \psi_{24}^{(1)-(5)-(7)+(11)}\right) \left(\frac{\pi i }{24k}\right)^{p}$ 
 \\
 $\frac{1}{2}$ & $U(2)$ & abelian & $\frac{1}{\sqrt{k}} e^{\pi i k}\sum_{p=0}^{\infty} \frac{1}{p!} L\left(-2p,\, \psi_{24}^{(1)-(5)-(7)+(11)}\right) \left(\frac{\pi i}{24k}\right)^{p}$ 
 \\
 $-\frac{3}{16}$ & $\{\pm1\}$ & non-abelian, real & $\tfrac{2}{\sqrt{3}}i^{\frac{3}{2}}e^{-\frac{3}{16} 2\pi i k} $ 
 \\
 $-\frac{11}{16}$ & $\{\pm1\}$ & non-abelian, real & $\tfrac{2}{\sqrt{3}}i^{\frac{3}{2}}e^{-\frac{3}{16} 2\pi i k}$ 
 \\
 $-\frac{1}{48}$ & $\{\pm1\}$ & non-abelian, complex & 0 
 \\
 $-\frac{25}{48}$ & $\{\pm1\}$ & non-abelian, complex & 0 
 \\
\end{tabular}
\end{table}

\subsubsection{{$W_{12}(2,5,5)$}}
For $W_{12}$, 
the confirmed conjecture \ref{CONJ} reads as
\[
\begin{aligned}
Z_{\mathrm{CS}}(W_{12};k)=\frac{1}{2i\sqrt{10k}}q^{\frac{19}{40}}[\widetilde{\Psi}_{10}^{(1)-2(5)+(9)} +2\mathrm{e}^{\frac{6}{5}\pi \mathrm{i} k}\widetilde{\Psi}_{10}^{(1)-2\cos\frac{2\pi}{5}(5)+(9)}
+2\mathrm{e}^{\frac{4}{5}\pi \mathrm{i} k}\widetilde{\Psi}_{10}^{(1)-2\cos\frac{4\pi}{5}(5)+(9)}]\bigg|_{q\to e^{2\pi i/k}}.
\end{aligned}
\]
The associated quantum modular form has basis 
\[
\vec{\psi} := \begin{pmatrix}
                \psi_{20}^{(1)+(9)} \\
                \psi_{20}^{(3)+(7)} \\
                \psi_{20}^{(5)}
              \end{pmatrix}
\]
and $\mathcal{S}$-matrix 
\[
\mathcal{S}=-\frac{i}{\sqrt{5}}\begin{pmatrix}
       2\sin\tfrac{\pi}{10} & 2\sin\tfrac{3\pi}{10} & 2 \\
       2\sin\tfrac{3\pi}{10} & 2\sin\tfrac{\pi}{10} & -2 \\
       1 & -1 & 1 
     \end{pmatrix}.
\]
Its asymptotic expansion is 
\[
\begin{aligned}
Z_{\mathrm{CS}}(W_{12};k) 
\sim &_1\frac{1}{2i\sqrt{10k}}q^{\frac{19}{40}}
\Biggl[ 
\Bigl( \sum_{p=0}^{\infty}\frac{1}{p!}L(-2p, \psi_{20}^{(1)-2(5)+(9)}) \bigl(\tfrac{\pi i\tau}{20}\bigr)^p \\
&\quad - \bigl(\tfrac{i}{\tau}\bigr)^{\frac{1}{2}} \sum_{n=1}^{\infty} \tfrac{i}{2\sqrt{5}} \mathrm{e}^{-\frac{1}{\tau}\frac{\pi i n^2}{20}}
\bigl( (5-\sqrt{5})\psi_{20}^{(1)+(9)} - (5+\sqrt{5})\psi_{20}^{(3)+(7)} \bigr) \Bigr) \\
&+ 2\mathrm{e}^{\tfrac{6}{5}\pi i k}
\Bigl( \sum_{p=0}^{\infty}\frac{1}{p!}L(-2p, \psi_{20}^{(1)+(9)}) \bigl(\tfrac{\pi i\tau}{20}\bigr)^p \\
&\quad - \bigl(\tfrac{i}{\tau}\bigr)^{\frac{1}{2}} \sum_{n=1}^{\infty} \tfrac{i}{2\sqrt{5}} \mathrm{e}^{-\frac{1}{\tau}\frac{\pi i n^2}{20}}\bigl( (1-\sqrt{5})\psi_{20}^{(1)+(9)} - (1+\sqrt{5})\psi_{20}^{(3)+(7)} - 4\psi_{20}^{(5)} \bigr) \Bigr)
\Biggr].
\end{aligned}
\]
 and the corresponding flat connections are listed in Table~\ref{tab:W12-flat} with omitted the overall factor $\frac{1}{2i\sqrt{2}}q^{\frac{19}{40}}$.
\begin{table}[h]
\centering
\caption{Transseries and classification of flat connections for $W_{12}$}
\label{tab:W12-flat}
\begin{tabular}{clclc}
 CS action & Stabilizer & Type & Transseries \\
 $0$ & $SU(2)$ & central & $\frac{1}{\sqrt{5k}} \sum_{p=0}^{\infty} \frac{1}{p!} L\left(-2p,\, \psi_{20}^{(1)-2(5)+(9)}\right) \left(\frac{\pi i}{20k}\right)^{p}$ 
 \\
 $\frac{2}{5}$ & $U(2)$ & abelian & $\frac{2}{\sqrt{5k}}e^{\tfrac{4\pi i k}{5}} \sum_{p=0}^{\infty} \frac{1}{p!} L\left(-2p,\, \psi_{20}^{(1)-2\cos\tfrac{4\pi}{5}(5) +(9)}\right) \left(\frac{\pi i }{20k}\right)^{p}$ 
 \\
 $\frac{3}{5}$ & $U(2)$ & abelian & $\frac{2}{\sqrt{5k}}e^{\tfrac{6\pi i k}{5}} \sum_{p=0}^{\infty} \frac{1}{p!} L\left(-2p,\, \psi_{20}^{(1)-2\cos\tfrac{2\pi}{5}(5) +(9)}\right) \left(\frac{\pi i }{20k}\right)^{p}$ 
 \\
 $-\frac{1}{40}$ & $\{\pm1\}$ & non-abelian, real & $-\sqrt{2}(\sqrt{5}-1)i^{\frac{3}{2}}e^{-\frac{1}{40} 2\pi i k}$ 
 \\
 $-\frac{9}{40}$ & $\{\pm1\}$ & non-abelian, real & $\sqrt{2}(\sqrt{5}+1)i^{\frac{3}{2}}e^{-\frac{9}{40} 2\pi i k}$ 
 \\
$-\frac{25}{40}$ & $\{\pm1\}$ & non-abelian, real & $4\sqrt{2}i^{\frac{3}{2}}e^{-\frac{25}{40} 2\pi i k}$ 
 \\
\end{tabular}
\end{table}

\subsubsection{{$Q_{12}(3,3,6)$}}
For $Q_{12}$, 
the confirmed conjecture \ref{CONJ} reads as
\[
Z_{\mathrm{CS}}(Q_{12};k)=\frac{1}{6i\sqrt{2k}}q^{\frac{11}{24}}[\widetilde{\Psi}_{6}^{5(1)-4(5)+(3)}+\mathrm{e}^{\frac{2\pi i k}{3}}\widetilde{\Psi}_{6}^{2(1)+(3)+2(5)}+\mathrm{e}^{\frac{4\pi i k}{3}}\widetilde{\Psi}_{6}^{2(1)-2(3)+2(5)}]\bigg|_{q\to e^{2\pi i/k}}.
\]
The associated quantum modular form has basis 
\[
\vec{\psi} := \begin{pmatrix}
                \psi_{12}^{(1)} \\
                \psi_{12}^{(2)+(4)}\\
                \psi_{12}^{(3)}\\
                \psi_{12}^{(5)}
              \end{pmatrix}
\]
and $\mathcal{S}$-matrix 
\[
\mathcal{S}=-\frac{i}{2\sqrt{3}}\begin{pmatrix}
      1 & \sqrt{3} & 2 & 1 \\
      2\sqrt{3} & 0 & 0 & -2\sqrt{3} \\
      2 & 0 & -2 & 2 \\
      1 & -\sqrt{3} & 2 & 1 
    \end{pmatrix}.
\]
Its asymptotic expansion is 
\[
\begin{aligned}
&Z_{\mathrm{CS}}(Q_{12};k)
\sim_1 \frac{1}{6i\sqrt{2k}}q^{\frac{11}{24}}\Biggl[ \Biggl( \sum_{p=0}^{\infty}
\frac{1}{p!}L(-2p, \psi_{12}^{5(1)+(3)-4(5)})\bigl(\tfrac{\pi i\tau}{12}\bigr)^p-\bigl(\tfrac{i}{\tau}\bigr)^{\frac{1}{2}}\sum_{n=1}^{\infty}\tfrac{-\sqrt{3}i}{2}
\mathrm{e}^{-\frac{1}{\tau}\frac{\pi i n^2}{12}}
\Bigl( (\psi_{12}^{(1)+(5)}+\psi_{12}^{(2)+(4)} \Bigr) \Biggr) \\
& \qquad +\mathrm{e}^{\frac{2\pi i k}{3}}\Biggl( \sum_{p=0}^{\infty}
\frac{1}{p!}L(-2p, \psi_{12}^{2(1)+(3)+2(5)})\bigl(\tfrac{\pi i\tau}{12}\bigr)^p
-\bigl(\tfrac{i}{\tau}\bigr)^{\frac{1}{2}}\sum_{n=1}^{\infty}\tfrac{-\sqrt{3}i}{2}
\mathrm{e}^{-\frac{1}{\tau}\frac{\pi i n^2}{12}}
\Bigl( 2\psi_{12}^{(1)+(3)+(5)} \Bigr) \Biggr)\\
& \qquad +\mathrm{e}^{\frac{4\pi i k}{3}}\Biggl( \sum_{p=0}^{\infty}
\frac{1}{p!}L(-2p, \psi_{12}^{2(1)-2(3)+2(5)})\bigl(\tfrac{\pi i\tau}{12}\bigr)^p -\bigl(\tfrac{i}{\tau}\bigr)^{\frac{1}{2}}\sum_{n=1}^{\infty}\tfrac{-\sqrt{3}i}{2}
\mathrm{e}^{-\frac{1}{\tau}\frac{\pi i n^2}{12}}
\Bigl( 4\psi_{12}^{(3)} \Bigr) \Biggr) \Biggr]
\end{aligned}
\]
 and the corresponding flat connections are listed in Table~\ref{tab:Q12-flat} with omitted the overall factor $\frac{1}{2i\sqrt{2}}q^{\frac{11}{24}}$.
\begin{table}[h]
\centering
\caption{Transseries and classification of flat connections for $Q_{12}$}
\label{tab:Q12-flat}
\begin{tabular}{clclc}
 CS action & Stabilizer & Type & Transseries \\
 $0$ & $SU(2)$ & central & $\frac{1}{3\sqrt{k}} \sum_{p=0}^{\infty} \frac{1}{p!} L\left(-2p,\, \psi_{12}^{5(1)+(3)-4(5)}\right) \left(\frac{\pi i }{12k}\right)^{p}$ 
 \\
 $\frac{1}{3}$ & $U(2)$ & abelian & $\frac{1}{3\sqrt{k}}e^{\tfrac{2\pi i k}{3}} \sum_{p=0}^{\infty} \frac{1}{p!} L\left(-2p,\, \psi_{12}^{2(1)+(3)+2(5)}\right) \left(\frac{\pi i}{12k}\right)^{p}$ 
 \\
 $\frac{2}{3}$ & $U(2)$ & abelian & $\frac{1}{3\sqrt{k}}e^{\tfrac{4\pi i k}{3}} \sum_{p=0}^{\infty} \frac{1}{p!} L\left(-2p,\, \psi_{12}^{2(1)-2(3)+2(5)}\right) \left(\frac{\pi i}{12k}\right)^{p}$ 
 \\
 $-\frac{1}{24}$ & $\{\pm1\}$ & non-abelian, real & $\tfrac{1}{\sqrt{3}}i^{\frac{3}{2}}e^{-\frac{1}{24} 2\pi i k}$ 
 \\
 $-\frac{1}{6}$ & $\{\pm1\}$ & non-abelian, real & $\tfrac{1}{2\sqrt{3}}i^{\frac{3}{2}}e^{-\frac{1}{6} 2\pi i k}$ 
 \\
 $-\frac{17}{24}$ & $\{\pm1\}$ & non-abelian, real & $\tfrac{2}{\sqrt{3}}i^{\frac{3}{2}}e^{-\frac{17}{24} 2\pi i k}$ 
 \\
\end{tabular}
\end{table}

\subsubsection{$S_{12}(3,4,5)$}
For $S_{12}$, the formula looks quite complicated and seems hard to draw the conclusion although it is a bit simpler than that of \cite{Hikami11} (\S 4.1.6).
\[
\begin{aligned}
&Z_{\mathrm{CS}}(S_{12};k)=\\
&\frac{1}{2\mathrm{i}\sqrt{26k}}q^{\frac{107}{240}}
\Bigl[(1+2\mathrm{e}^{\frac{5}{13}2\pi\mathrm{i}k}+2\mathrm{e}^{\frac{7}{13}2\pi\mathrm{i}k}
+2\mathrm{e}^{\frac{6}{13}2\pi\mathrm{i}k}+2\mathrm{e}^{\frac{2}{13}2\pi\mathrm{i}k}
+2\mathrm{e}^{\frac{8}{13}2\pi\mathrm{i}k}+2\mathrm{e}^{\frac{11}{13}2\pi\mathrm{i}k})
\widetilde{\Psi}_{780}^{(13)-(403)-(533)-(637)}\\
&\!+\!(1\!+\!2\!\cos\!{\tfrac{6\pi}{13}}\mathrm{e}^{\frac{5}{13}2\pi\mathrm{i}k}
\!+\!2\!\cos\!\tfrac{12\pi}{13}\mathrm{e}^{\frac{7}{13}2\pi\mathrm{i}k}
\!+\!2\!\cos\!\tfrac{8\pi}{13}\mathrm{e}^{\frac{6}{13}2\pi\mathrm{i}k}
\!+\!2\!\cos\!\tfrac{2\pi}{13}\mathrm{e}^{\frac{2}{13}2\pi\mathrm{i}k}
\!+\!2\!\cos\!\tfrac{4\pi}{13}\mathrm{e}^{\frac{8}{13}2\pi\mathrm{i}k}
\!+\!2\!\cos\!\tfrac{10\pi}{13}\mathrm{e}^{\frac{11}{13}2\pi\mathrm{i}k})\times \\
&\times\widetilde{\Psi}_{780}^{-(37)+(67)+(197)+(323)+(427)+(557)-(587)+(613)}\\
&\!+\!(1\!+\!2\!\cos\!\tfrac{12\pi}{13}\mathrm{e}^{\frac{5}{13}2\pi\mathrm{i}k}
\!+\!2\!\cos\!\tfrac{2\pi}{13}\mathrm{e}^{\frac{7}{13}2\pi\mathrm{i}k}
\!+\!2\!\cos\!\tfrac{10\pi}{13}\mathrm{e}^{\frac{6}{13}2\pi\mathrm{i}k}
\!+\!2\!\cos\!\tfrac{4\pi}{13}\mathrm{e}^{\frac{2}{13}2\pi\mathrm{i}k}
\!+\!2\!\cos\!\tfrac{8\pi}{13}\mathrm{e}^{\frac{8}{13}2\pi\mathrm{i}k}
\!+\!2\!\cos\!\tfrac{6\pi}{13}\mathrm{e}^{\frac{11}{13}2\pi\mathrm{i}k})\times \\
&\times\widetilde{\Psi}_{780}^{-(43)-(173)-(277)-(347)+(373)+(563)+(667)-(763)}\\
&\!+\!(1\!+\!2\!\cos\!\tfrac{8\pi}{13}\mathrm{e}^{\frac{5}{13}2\pi\mathrm{i}k}
\!+\!2\!\cos\!\tfrac{10\pi}{13}\mathrm{e}^{\frac{7}{13}2\pi\mathrm{i}k}
\!+\!2\!\cos\!\tfrac{2\pi}{13}\mathrm{e}^{\frac{6}{13}2\pi\mathrm{i}k}
\!+\!2\!\cos\!\tfrac{6\pi}{13}\mathrm{e}^{\frac{2}{13}2\pi\mathrm{i}k}
\!+\!2\!\cos\!\tfrac{12\pi}{13}\mathrm{e}^{\frac{8}{13}2\pi\mathrm{i}k}
\!+\!2\!\cos\!\tfrac{4\pi}{13}\mathrm{e}^{\frac{11}{13}2\pi\mathrm{i}k})\times \\
&\times\widetilde{\Psi}_{780}^{-(163)-(227)+(253)-(293)-(397)-(643)+(683)-(773)}\\
&\!+\!(1\!+\!2\!\cos\!\tfrac{2\pi}{13}\mathrm{e}^{\frac{5}{13}2\pi\mathrm{i}k}
\!+\!2\!\cos\!\tfrac{4\pi}{13}\mathrm{e}^{\frac{7}{13}2\pi\mathrm{i}k}
\!+\!2\!\cos\!\tfrac{6\pi}{13}\mathrm{e}^{\frac{6}{13}2\pi\mathrm{i}k}
\!+\!2\!\cos\!\tfrac{8\pi}{13}\mathrm{e}^{\frac{2}{13}2\pi\mathrm{i}k}
\!+\!2\!\cos\!\tfrac{10\pi}{13}\mathrm{e}^{\frac{8}{13}2\pi\mathrm{i}k}
\!+\!2\!\cos\!\tfrac{12\pi}{13}\mathrm{e}^{\frac{11}{13}2\pi\mathrm{i}k})\times \\
&\times\widetilde{\Psi}_{780}^{(83)+(187)+(203)+(307)+(317)+(437)-(707)+(733)}\\
&\!+\!(1\!+\!2\!\cos\!\tfrac{4\pi}{13}\mathrm{e}^{\frac{5}{13}2\pi\mathrm{i}k}
\!+\!2\!\cos\!\tfrac{8\pi}{13}\mathrm{e}^{\frac{7}{13}2\pi\mathrm{i}k}
\!+\!2\!\cos\!\tfrac{12\pi}{13}\mathrm{e}^{\frac{6}{13}2\pi\mathrm{i}k}
\!+\!2\!\cos\!\tfrac{10\pi}{13}\mathrm{e}^{\frac{2}{13}2\pi\mathrm{i}k}
\!+\!2\!\cos\!\tfrac{6\pi}{13}\mathrm{e}^{\frac{8}{13}2\pi\mathrm{i}k}
\!+\!2\!\cos\!\tfrac{2\pi}{13}\mathrm{e}^{\frac{11}{13}2\pi\mathrm{i}k})\times \\
&\times\widetilde{\Psi}_{780}^{-(107)+(133)-(283)-(413)-(517)-(523)-(653)-(757)}\\
&\!+\!(1\!+\!2\!\cos\!\tfrac{10\pi}{13}\mathrm{e}^{\frac{5}{13}2\pi\mathrm{i}k}
\!+\!2\!\cos\!\tfrac{6\pi}{13}\mathrm{e}^{\frac{7}{13}2\pi\mathrm{i}k}
\!+\!2\!\cos\!\tfrac{4\pi}{13}\mathrm{e}^{\frac{6}{13}2\pi\mathrm{i}k}
\!+\!2\!\cos\!\tfrac{12\pi}{13}\mathrm{e}^{\frac{2}{13}2\pi\mathrm{i}k}
\!+\!2\!\cos\!\tfrac{2\pi}{13}\mathrm{e}^{\frac{8}{13}2\pi\mathrm{i}k}
\!+\!2\!\cos\!\tfrac{8\pi}{13}\mathrm{e}^{\frac{11}{13}2\pi\mathrm{i}k})\times \\
&\times\widetilde{\Psi}_{780}^{-(53)+(77)-(157)+(443)-(467)+(493)+(547)+677}
\Bigl]. 
\end{aligned}
\sim_1
\]
\subsubsection{$U_{12}(4,4,4)$}
For $U_{12}$, 
the confirmed conjecture \ref{CONJ} reads as
\[
Z_{\mathrm{CS}}(U_{12};k)=\frac{1}{2i\sqrt{2k}}q^{\frac{7}{16}}[\widetilde{\Psi}_{4}^{(1)-3(3)}+3\mathrm{e}^{\pi i k}\widetilde{\Psi}_{4}^{(1)+(3)}]\bigg|_{q\to e^{2\pi i/k}}.
\]
The associated quantum modular form has basis 
\[
\vec{\psi} := \begin{pmatrix}
                \psi_{8}^{(1)} \\
               \psi_{8}^{(2)} \\
               \psi_{8}^{(3)}
              \end{pmatrix}
\]
and $\mathcal{S}$-matrix 
\[
\mathcal{S}=-\frac{i}{2}\begin{pmatrix}
              1 & \sqrt{2} & 1 \\
              \sqrt{2} & 0 & -\sqrt{2} \\
              1 & -\sqrt{2} & 1 
            \end{pmatrix}.
\]
Its asymptotic expansion is 
\[
\begin{aligned}
Z_{\mathrm{CS}}(U_{12};k)
& \sim_1 \frac{1}{2i\sqrt{2k}}q^{\frac{7}{16}}\Biggl[ \Biggl( \sum_{p=0}^{\infty}
\frac{1}{p!}L(-2p, \psi_{8}^{(1)-3(3)})\bigl(\tfrac{\pi i\tau}{8}\bigr)^p-i\bigl(\tfrac{i}{\tau}\bigr)^{\frac{1}{2}}\sum_{n=1}^{\infty}
\mathrm{e}^{-\frac{1}{\tau}\frac{\pi i n^2}{8}}
\Bigl( (\psi_{8}^{(1)+(3)}-2\sqrt{2}\psi_{8}^{(2)} \Bigr) \Biggr) \\
& \qquad +3\mathrm{e}^{\pi i k}\Biggl( \sum_{p=0}^{\infty}
\frac{1}{p!}L(-2p, \psi_{8}^{(1)+(3)})\bigl(\tfrac{\pi i\tau}{8}\bigr)^p+i\bigl(\tfrac{i}{\tau}\bigr)^{\frac{1}{2}}\sum_{n=1}^{\infty}
\mathrm{e}^{-\frac{1}{\tau}\frac{\pi i n^2}{8}}
\psi_{8}^{(1)+(3)} \Biggr) \Biggr]
\end{aligned}
\]
 and the corresponding flat connections are listed in Table~\ref{tab:U12-flat} with omitted the overall factor $\frac{1}{2i\sqrt{2}}q^{\frac{7}{16}}$.
\begin{table}[h]
\centering
\caption{Transseries and classification of flat connections for $U_{12}$}
\label{tab:U12-flat}
\begin{tabular}{clclc}
 CS action & Stabilizer & Type & Transseries \\
 $0$ & $SU(2)$ & central & $\frac{1}{\sqrt{k}} \sum_{p=0}^{\infty} \frac{1}{p!} L\left(-2p,\, \psi_{8}^{(1)-3(3)}\right) \left(\frac{\pi i }{8k}\right)^{p}$ 
 \\
 $\frac{1}{2}$ & $U(2)$ & abelian & $\frac{3}{\sqrt{k}}e^{\pi i k}\sum_{p=0}^{\infty} \frac{1}{p!} L\left(-2p,\, \psi_{8}^{(1)+(3)}\right) \left(\frac{\pi i}{8k}\right)^{p}$ 
 \\
 $-\frac{1}{16}$ & $\{\pm1\}$ & non-abelian, real & $-i^{\frac{3}{2}}e^{-\frac{1}{16} 2\pi i k}$ 
 \\
 $-\frac{1}{4}$ & $\{\pm1\}$ & non-abelian, real & $\sqrt{2}i^{\frac{3}{2}}e^{-\frac{1}{4} 2\pi i k}$ 
 \\
  $-\frac{9}{16}$ & $\{\pm1\}$ & non-abelian, real & $3i^{\frac{3}{2}}e^{-\frac{9}{16} 2\pi i k}$ 
 \\
\end{tabular}
\end{table}

\subsection{Non self-dual cases. }
The transseries for the four dual pairs are presented in Table~\ref{tab:E13-flat}-Table~\ref{tab:W13-flat}.. The central and abelian flat connections of each pair satisfy {$\mathrm{CS}(Y) \equiv -\mathrm{CS}(Y^*) \pmod{\mathbb{Z}}$ as observed by Hikami for the WRT invariants. It seems that there is no such succinct relations for nonabelian real or complex connections. }

\subsubsection{{$E_{13}(2,4,5)$}}

For $E_{13}$, 
the confirmed conjecture \ref{CONJ} reads as
\[
Z_{\mathrm{CS}}(E_{13};k)=\frac{1}{4i\sqrt{k}}q^{\frac{19}{80}}(1+\mathrm{e}^{\pi i k})
\widetilde{\Psi}_{20}^{(1)-(9)-(11)+(19)}\bigg|_{q\to e^{2\pi i/k}}.
\]
The associated quantum modular form has basis 
\[
\vec{\psi} := \begin{pmatrix}
                \psi_{40}^{(1)-(9)} \\
                \psi_{40}^{(3)+(13)} \\
                \psi_{40}^{(4)+(16)}\\
                \psi_{40}^{(7)+(17)}\\
                \psi_{40}^{(8)+(12)}\\
                \psi_{40}^{(11)-(19)}
              \end{pmatrix}
\]
and $\mathcal{S}$-matrix 
\[
\mathcal{S}=\frac{i}{\sqrt{5}}\begin{pmatrix}
    \sin\tfrac{\pi}{5} & -\sin\tfrac{2\pi}{5} & -\sqrt{2}\sin\tfrac{\pi}{5} 
    & -\sin\tfrac{2\pi}{5} & -\sqrt{2}\sin\tfrac{2\pi}{5} & -\sin\tfrac{\pi}{5} \\
    -\sin\tfrac{2\pi}{5} & -\sin\tfrac{\pi}{5} & -\sqrt{2}\sin\tfrac{2\pi}{5} 
    & -\sin\tfrac{\pi}{5} & \sqrt{2}\sin\tfrac{\pi}{5} & \sin\tfrac{2\pi}{5} \\
    -\sqrt{2}\sin\tfrac{\pi}{5} & -\sqrt{2}\sin\tfrac{2\pi}{5} & 0 
    & \sqrt{2}\sin\tfrac{2\pi}{5} & 0 &  -\sqrt{2}\sin\tfrac{\pi}{5} \\
    -\sin\tfrac{2\pi}{5} & -\sin\tfrac{\pi}{5} & \sqrt{2}\sin\tfrac{2\pi}{5} 
    & -\sin\tfrac{\pi}{5} & -\sqrt{2}\sin\tfrac{\pi}{5} & \sin\tfrac{2\pi}{5} \\
    -\sqrt{2}\sin\tfrac{2\pi}{5} & \sqrt{2}\sin\tfrac{\pi}{5} & 0 
    & -\sqrt{2}\sin\tfrac{\pi}{5} & 0 & -\sqrt{2}\sin\tfrac{2\pi}{5} \\
    -\sin\tfrac{\pi}{5} & \sin\tfrac{2\pi}{5} & -\sqrt{2}\sin\tfrac{\pi}{5} 
    & \sin\tfrac{2\pi}{5} & -\sqrt{2}\sin\tfrac{2\pi}{5} & \sin\tfrac{\pi}{5}
  \end{pmatrix}.
\]
Its asymptotic expansion is 
\[
\begin{aligned}
Z_{\mathrm{CS}}(E_{13};k)
\sim&_1\frac{1}{4i\sqrt{k}}q^{\frac{19}{80}}(1+\mathrm{e}^{\pi i k})\Biggl[ \sum_{p=0}^{\infty}
\frac{1}{p!}L(-2p, \psi_{40}^{(1)-(9)-(11)+(19)})\bigl(\tfrac{\pi i\tau}{40}\bigr)^p \\
&\qquad -\bigl(\tfrac{i}{\tau}\bigr)^{\frac{1}{2}}\sum_{n=1}^{\infty}\tfrac{2i}{\sqrt{5}}\mathrm{e}^{-\frac{1}{\tau}\frac{\pi i n^2}{40}}
\Bigl( \sin\tfrac{\pi}{5}\,\psi_{40}^{(1)-(9)-(11)+(19)} - \cos\tfrac{\pi}{10}\,\psi_{40}^{(3)+(7)+(13)+(17)} \Bigr) \Biggr]
\end{aligned}
\]
 and the corresponding flat connections are listed in Table~\ref{tab:E13-flat} with omitted the overall factor $\frac{1}{2i\sqrt{2}}q^{\frac{19}{80}}$.
\begin{table}[h]
\centering
\caption{Transseries and classification of flat connections for $E_{13}$}
\label{tab:E13-flat}
\begin{tabular}{clclc}
 CS action & Stabilizer & Type & Transseries \\
 $0$ & $SU(2)$ & central & $\frac{1}{\sqrt{2k}} \sum_{p=0}^{\infty} \frac{1}{p!} L\left(-2p,\, \psi_{40}^{(1)-(9)-(11)+(19)}\right) \left(\frac{\pi i}{40k}\right)^{p}$ 
 \\
 $\frac{1}{2}$ & $U(2)$ & abelian & $\frac{1}{\sqrt{2k}} e^{\pi i k}\sum_{p=0}^{\infty} \frac{1}{p!} L\left(-2p,\, \psi_{40}^{(1)-(9)-(11)+(19)}\right) \left(\frac{\pi i}{40k}\right)^{p}$ 
 \\
 $-\frac{9}{80}$ & $\{\pm1\}$ & non-abelian, real & $ \frac{2\sqrt{10}i^{\frac{3}{2}}}{5} \cos\tfrac{\pi}{10} e^{-\frac{9}{80} 2\pi i k} $ 
 \\
 $-\frac{49}{80}$ & $\{\pm1\}$ & non-abelian, real & $\frac{2\sqrt{10}i^{\frac{3}{2}}}{5} \cos\tfrac{\pi}{10} e^{-\frac{49}{80} 2\pi i k}  $ 
 \\
 $-\frac{1}{80}$ & $\{\pm1\}$ & non-abelian, complex & 0
 \\
 $-\frac{41}{80}$ & $\{\pm1\}$ & non-abelian, complex & 0
 \\
\end{tabular}
\end{table}

\subsubsection{{$Z_{11}(2,3,8)$}}

For $Z_{11}$, 
the confirmed conjecture \ref{CONJ} reads as
\[
Z_{\mathrm{CS}}(Z_{11};k)=\frac{1}{4i\sqrt{k}}q^{\frac{71}{96}}(1+\mathrm{e}^{\pi i k})\widetilde{\Psi}_{24}^{(1)-(7)-(17)+(23)}
\bigg|_{q\to e^{2\pi i/k}}.
\]
The associated quantum modular form has basis 
\[
\vec{\psi} := \begin{pmatrix}
                \psi_{48}^{(1)-(17)} \\
                \psi_{48}^{(2)+(10)+(14)+(22)} \\
                \psi_{48}^{(5)+(11)}\\
                \psi_{48}^{(7)-(23)}\\
                \psi_{48}^{(8)+(16)}\\
                \psi_{48}^{(13)+(19)}
              \end{pmatrix}
\]
and $\mathcal{S}$-matrix 
\[
\mathcal{S}=\frac{i}{2\sqrt{2}}
\begin{pmatrix}
\sqrt{2}\sin\frac{\pi}{8} & -1
& -\sqrt{2}\cos\frac{\pi}{8}
& -\sqrt{2}\sin\frac{\pi}{8}
& -\sqrt{2}
& -\sqrt{2}\cos\frac{\pi}{8}\\
-2 & 0 & -2 & -2 & 0 & 2\\
-\sqrt{2}\cos\frac{\pi}{8} & -1
& -\sqrt{2}\sin\frac{\pi}{8}
& \sqrt{2}\cos\frac{\pi}{8}
& \sqrt{2}
& -\sqrt{2}\sin\frac{\pi}{8}\\
-\sqrt{2}\sin\frac{\pi}{8} & -1
& \sqrt{2}\cos\frac{\pi}{8}
& \sqrt{2}\sin\frac{\pi}{8}
& -\sqrt{2}
& \sqrt{2}\cos\frac{\pi}{8}\\
-\sqrt{2} & 0 & \sqrt{2} & -\sqrt{2} & 0 & -\sqrt{2}\\
-\sqrt{2}\cos\frac{\pi}{8} & 1
& -\sqrt{2}\sin\frac{\pi}{8}
& \sqrt{2}\cos\frac{\pi}{8}
& -\sqrt{2}
& -\sqrt{2}\sin\frac{\pi}{8}
\end{pmatrix}.
\]
Its asymptotic expansion is 
\[
\begin{aligned}
Z_{\mathrm{CS}}(Z_{11};k)
\sim&_1\frac{1}{4i\sqrt{k}}q^{\frac{71}{96}}(1+\mathrm{e}^{\pi i k})\Biggl[ \sum_{p=0}^{\infty}
\frac{1}{p!}L(-2p, \psi_{48}^{(1)-(7)-(17)+(23)})\bigl(\tfrac{\pi i\tau}{48}\bigr)^p \\
&\qquad -i\bigl(\tfrac{i}{\tau}\bigr)^{\frac{1}{2}}\sum_{n=1}^{\infty}\mathrm{e}^{-\frac{1}{\tau}\frac{\pi i n^2}{48}}
\Bigl( \sin\tfrac{\pi}{8}\,\psi_{48}^{(1)-(7)-(17)+(23)} - \cos\tfrac{\pi}{8}\,\psi_{48}^{(5)+(11)+(13)+(19)} \Bigr) \Biggr]
\end{aligned}
\]
 and the corresponding flat connections are listed in Table~\ref{tab:Z11-flat} with omitted the overall factor $\frac{1}{2i\sqrt{2}}q^{\frac{71}{96}}$.

\begin{table}[h]
\centering
\caption{Transseries and classification of flat connections for $Z_{11}$}
\label{tab:Z11-flat}
\begin{tabular}{clclc}
 CS action & Stabilizer & Type & Transseries \\
 $0$ & $SU(2)$ & central & $\frac{1}{\sqrt{2k}} \sum_{p=0}^{\infty} \frac{1}{p!} L\left(-2p,\, \psi_{48}^{(1)-(7)-(17)+(23)}\right) \left(\frac{\pi i}{48k}\right)^{p}$ 
 \\
 $\frac{1}{2}$ & $U(2)$ & abelian & $\frac{1}{\sqrt{2k}} e^{\pi i k}\sum_{p=0}^{\infty} \frac{1}{p!} L\left(-2p,\, \psi_{48}^{(1)-(7)-(17)+(23)}\right) \left(\frac{\pi i}{48k}\right)^{p}$ 
 \\
 $-\frac{25}{96}$ & $\{\pm1\}$ & non-abelian, real & $ \sqrt{2}i^{\frac{3}{2}} \cos\tfrac{\pi}{8} e^{-\frac{25}{96} 2\pi i k} $ 
 \\
 $-\frac{73}{96}$ & $\{\pm1\}$ & non-abelian, real & $\sqrt{2}i^{\frac{3}{2}} \cos\tfrac{\pi}{8} e^{-\frac{73}{96} 2\pi i k}  $ 
 \\
 $-\frac{1}{96}$ & $\{\pm1\}$ & non-abelian, complex & 0
 \\
 $-\frac{49}{96}$ & $\{\pm1\}$ & non-abelian, complex & 0
 \\
\end{tabular}
\end{table}

\subsubsection{$E_{14}(3,3,4)$}
For $E_{14}$, 
the confirmed conjecture \ref{CONJ} reads as
\[
Z_{\mathrm{CS}}(E_{14};k)=\frac{1}{2\mathrm{i}\sqrt{6k}}q^{-\frac{1}{48}}(\widetilde{\Psi}_{12}^{(1)-(7)-2(9)}+
2\mathrm{e}^{\frac{4}{3}\pi \mathrm{i} k}\widetilde{\Psi}_{12}^{(1)-(7)+(9)})\bigg|_{q\to e^{2\pi i/k}}. 
\]
The associated quantum modular form has basis 
\[
\vec{\psi} := \begin{pmatrix}
                \psi_{24}^{(1)-(7)} \\
                \psi_{24}^{(2)+(10)} \\
                \psi_{24}^{(3)} \\
                \psi_{24}^{(5)-(11)} \\
                \psi_{24}^{(6)} \\
                \psi_{24}^{(9)}
              \end{pmatrix}
\]
and $\mathcal{S}$-matrix 
\[
\mathcal{S}=-\frac{i}{2\sqrt{3}}\begin{pmatrix}
    -1 & \sqrt{2} & 2 & 1 & 2\sqrt{2} & 2 \\
    \sqrt{2} & 0 & 2\sqrt{2} & \sqrt{2} & 0 & -2\sqrt{2} \\
    1 & \sqrt{2} & 1 & -1 & -\sqrt{2} & 1 \\
    1 & \sqrt{2} & -2 & -1 & 2\sqrt{2} & -2 \\
    \sqrt{2} & 0 & -\sqrt{2} & \sqrt{2} & 0 & \sqrt{2} \\
    1 & -\sqrt{2} & 1 & -1 & \sqrt{2} & 1
  \end{pmatrix}.
\]
Its asymptotic expansion is 
\[
\begin{aligned}
Z_{\mathrm{CS}}(E_{14};k)&\sim_1 \frac{1}{2i\sqrt{6k}}q^{-\frac{1}{48}}\Biggl[\Biggl( \sum_{p=0}^{\infty}
\frac{1}{p!}L(-2p, \psi_{24}^{(1)-(7)+2(9)})\bigl(\tfrac{\pi i\tau}{24}\bigr)^p \\
& \qquad -\bigl(\tfrac{i}{\tau}\bigr)^{\frac{1}{2}}\sum_{n=1}^{\infty}\tfrac{i}{2\sqrt{3}}\mathrm{e}^{-\frac{1}{\tau}\frac{\pi i n^2}{24}}
\Bigl( -\psi_{24}^{(1)-(5)-(7)+(11)}+\sqrt{2}\psi_{24}^{(2)+(10)}-4\psi_{24}^{(3)+(9)} \Bigr) \Biggr) \\
& \qquad +2\mathrm{e}^{\frac{4\pi i k}{3}}\Biggl( \sum_{p=0}^{\infty}
\frac{1}{p!}L(-2p, \psi_{24}^{(1)-(7)+(9)})\bigl(\tfrac{\pi i\tau}{24}\bigr)^p   -\bigl(\tfrac{i}{\tau}\bigr)^{\frac{1}{2}}\sum_{n=1}^{\infty}\tfrac{-\sqrt{3}i}{2}\mathrm{e}^{-\frac{1}{\tau}\frac{\pi i n^2}{24}}
\Bigl( \psi_{24}^{(3)+(9)}+\sqrt{2}\psi_{24}^{(6)} \Bigr) \Biggr) \Biggr]
\end{aligned}
\]
 and the corresponding flat connections are listed in Table~\ref{tab:E14-flat} with omitted the overall factor $\frac{1}{2i\sqrt{2}}q^{-\frac{1}{48}}$.   
\begin{table}[h]
\centering
\caption{Transseries and classification of flat connections for $E_{14}$}
\label{tab:E14-flat}
\begin{tabular}{clclc}
 CS action & Stabilizer & Type & Transseries \\
 $0$ & $SU(2)$ & central & $\frac{1}{\sqrt{3k}} \sum_{p=0}^{\infty} \frac{1}{p!} L\left(-2p,\, \psi_{24}^{(1)-(7)+2(9)}\right) \left(\frac{\pi i}{24k}\right)^{p}$ 
 \\
 ${\frac{2}{3}}$ & $U(2)$ & abelian & $\frac{1}{\sqrt{3k}} {e^{\frac{4\pi i k}{3}}\sum_{p=0}^{\infty} \frac{1}{p!} L\left(-2p,\, \psi_{24}^{(1)-(7)+(9)}\right) \left(\frac{\pi i}{24k}\right)^{p}}$ 
 \\
 $-\frac{1}{12}$ & $\{\pm1\}$ & non-abelian, real & $- \frac{2\sqrt{2} i^{\frac{3}{2}}}{3} e^{-\frac{1}{12} 2\pi i k} $ 
 \\
 $-\frac{3}{16}$ & $\{\pm1\}$ & non-abelian, real & $\frac{2 i^{\frac{3}{2}}}{3} e^{-\frac{3}{16} 2\pi i k}  $ 
 \\
 $-\frac{25}{48}$ & $\{\pm1\}$ & non-abelian, real & $-i^{\frac{3}{2}} e^{-\frac{25}{48} 2\pi i k}  $ 
 \\
 $-\frac{1}{24}$ & $\{\pm1\}$ & non-abelian, complex & 0
 \\
 
\end{tabular}
\end{table}

\subsubsection{{$Q_{10}(2,3,9)$}}

For $Q_{10}$, 
the confirmed conjecture \ref{CONJ} reads as
\[
Z_{\mathrm{CS}}(Q_{10};k)=\frac{1}{2i\sqrt{6k}}q^{\frac{71}{72}}[(1+2\mathrm{e}^{\frac{2}{3}\pi i k})\widetilde{\Psi}_{18}^{(1)+(17)}-(1-\mathrm{e}^{\frac{2}{3}\pi i k})\widetilde{\Psi}_{18}^{(5)+(13)}\bigg|_{q\to e^{2\pi i/k}}.
\]
The associated quantum modular form has basis 
\[
\vec{\psi} := \begin{pmatrix}
                \psi_{36}^{(1)+(17)} \\
                \psi_{36}^{(3)+2(9)+(15)} \\
                \psi_{36}^{(5)+(13)}\\
                \psi_{36}^{(7)+(11)}
              \end{pmatrix}
\]
and $\mathcal{S}$-matrix 
\[
\mathcal{S}=-\frac{i}{3}\begin{pmatrix}
       2\sin\tfrac{\pi}{18} & 1 & 2\sin\tfrac{5\pi}{18} & 2\sin\tfrac{7\pi}{18} \\
       3 & 0 & 3 & -3 \\
       2\sin\tfrac{5\pi}{18} & 1 & -2\sin\tfrac{7\pi}{18} & -2\sin\tfrac{\pi}{18} \\
       2\sin\tfrac{7\pi}{18} & -1 & -2\sin\tfrac{\pi}{18} & 2\sin\tfrac{5\pi}{18} 
     \end{pmatrix}.
\]
Its asymptotic expansion is 
\[
\begin{aligned}
& Z_{\mathrm{CS}}(Q_{10};k)\sim_1 \frac{1}{2i\sqrt{6k}}q^{\frac{71}{72}}\Biggl[ (1+2\mathrm{e}^{\frac{2\pi i k}{3}})\Biggl( \sum_{p=0}^{\infty}
\frac{1}{p!}L(-2p, \psi_{36}^{(1)+(17)})\bigl(\tfrac{\pi i\tau}{36}\bigr)^p \\
& \qquad -\bigl(\tfrac{i}{\tau}\bigr)^{\frac{1}{2}}\sum_{n=1}^{\infty}\tfrac{i}{3}\mathrm{e}^{-\frac{1}{\tau}\frac{\pi i n^2}{36}}
\Bigl( -2\cos\tfrac{4\pi}{9}\,\psi_{36}^{(1)+(17)}-\psi_{36}^{(3)+2(9)+(15)}-2\cos\tfrac{2\pi}{9}\,\psi_{36}^{(5)+(13)} -2\cos\tfrac{\pi}{9}\,\psi_{36}^{(7)+(11)} \Bigr) \Biggr) \\
& \qquad +(-1+\mathrm{e}^{\frac{2\pi i k}{3}})\Biggl( \sum_{p=0}^{\infty}
\frac{1}{p!}L(-2p, \psi_{36}^{(5)+(13)})\bigl(\tfrac{\pi i\tau}{36}\bigr)^p \\
& \qquad -\bigl(\tfrac{i}{\tau}\bigr)^{\frac{1}{2}}\sum_{n=1}^{\infty}\tfrac{i}{3}\mathrm{e}^{-\frac{1}{\tau}\frac{\pi i n^2}{36}}
\Bigl( 2\cos\tfrac{2\pi}{9}\,\psi_{36}^{(1)+(17)}+\psi_{36}^{(3)+2(9)+(15)}-2\cos\tfrac{\pi}{9}\,\psi_{36}^{(5)+(13)} -2\cos\tfrac{4\pi}{9}\,\psi_{36}^{(7)+(11)} \Bigr) \Biggr) \Biggr]
\end{aligned}
\]
 and the corresponding flat connections are listed in Table~\ref{tab:Q10-flat} with omitted the overall factor $\frac{1}{2i\sqrt{2}}q^{\frac{71}{72}}$.
\begin{table}[h]
\centering
\caption{Transseries and classification of flat connections for $Q_{10}$}
\label{tab:Q10-flat}
\begin{tabular}{clclc}
 CS action & Stabilizer & Type & Transseries \\
 $0$ & $SU(2)$ & central & $\frac{1}{\sqrt{3k}} \sum_{p=0}^{\infty} \frac{1}{p!} L\left(-2p,\, \psi_{36}^{(1)-(5)-(13)+(17)}\right) \left(\frac{\pi i}{36k}\right)^{p}$ 
 \\
 $\frac{1}{3}$ & $U(2)$ & abelian & $\frac{1}{\sqrt{3k}} e^{\frac{2\pi i k}{3}}\sum_{p=0}^{\infty} \frac{1}{p!} L\left(-2p,\, \psi_{36}^{2(1)+(5)+(13)+2(17)}\right) \left(\frac{\pi i}{36k}\right)^{p}$ 
 \\
 $-\frac{25}{72}$ & $\{\pm1\}$ & non-abelian, real & $ \frac{4 i^{\frac{3}{2}}}{3} \cos\tfrac{\pi}{18} e^{-\frac{25}{72} 2\pi i k} $ 
 \\
 $-\frac{49}{72}$ & $\{\pm1\}$ & non-abelian, real & $\frac{4 i^{\frac{3}{2}}}{3} \cos\tfrac{5\pi}{18} e^{-\frac{49}{72} 2\pi i k}  $ 
 \\
 $-\frac{57}{72}$ & $\{\pm1\}$ & non-abelian, real & $\frac{2i^{\frac{3}{2}}}{3} e^{-\frac{57}{72} 2\pi i k}  $ 
 \\
 $-\frac{1}{72}$ & $\{\pm1\}$ & non-abelian, complex & 0
 \\
 
\end{tabular}
\end{table}

\subsubsection{$Q_{11}(2,4,7)$}
For $Q_{11}$, 
the confirmed conjecture \ref{CONJ} reads as
\[
\begin{aligned}
Z_{\mathrm{CS}}(Q_{11};k)=\frac{1}{4\mathrm{i}\sqrt{3k}}q^{\frac{81}{112}}
[&(1+2\mathrm{e}^{\frac{5}{3}\pi\mathrm{i}k}+2\mathrm{e}^{\frac{2}{3}\pi\mathrm{i}k}+\mathrm{e}^{\pi\mathrm{i}k})
\widetilde{\Psi}_{84}^{(3)+(39)+(45)+(81)}\\
&+(1-\mathrm{e}^{\frac{5}{3}\pi\mathrm{i}k}-\mathrm{e}^{\frac{2}{3}\pi\mathrm{i}k}+\mathrm{e}^{\pi\mathrm{i}k})
\widetilde{\Psi}_{84}^{-(11)-(17)+(25)-(31)-(53)+(59)-(67)-(73)}]\bigg|_{q\to e^{2\pi i/k}}. 
\end{aligned}
\]
The associated quantum modular form has basis 
\[
\vec{\psi} := \begin{pmatrix}
                \psi_{168}^{(1)+(13)-(29)-(41)-(43)-(55)+(71)+(83)} \\
                \psi_{168}^{(3)+(39)+(45)+(81)} \\
                \psi_{168}^{(5)+(19)+(23)-(37)-(47)+(61)+(65)+(79)} \\
                 \psi_{168}^{(9)-(33)-(51)+(75)} \\
                \psi_{168}^{(11)+(17)-(25)+(31)+(53)-(59)+(67)+(73)} \\
                   \psi_{168}^{(15)+(27)+(57)+(69)} 
              \end{pmatrix}
\]
and $\mathcal{S}$-matrix 
\[
\mathcal{S}=\frac{2i}{\sqrt{21}}
\begin{pmatrix}
\sin\frac{\pi}{7}
&-2\sin\frac{2\pi}{7}
&-\sin\frac{\pi}{7}
&2\sin\frac{\pi}{7}
&-\sin\frac{2\pi}{7}
&-2\sin\frac{3\pi}{7}\\

-\sin\frac{2\pi}{7}
&\sin\frac{\pi}{7}
&-\sin\frac{3\pi}{7}
&-\sin\frac{3\pi}{7}
&-\sin\frac{\pi}{7}
&-\sin\frac{2\pi}{7}\\

-\sin\frac{\pi}{7}
&-2\sin\frac{3\pi}{7}
&\sin\frac{2\pi}{7}
&-2\sin\frac{2\pi}{7}
&-\sin\frac{3\pi}{7}
&2\sin\frac{\pi}{7}\\

\sin\frac{\pi}{7}
&-\sin\frac{3\pi}{7}
&-\sin\frac{2\pi}{7}
&-\sin\frac{2\pi}{7}
&\sin\frac{3\pi}{7}
&\sin\frac{\pi}{7}\\

-\sin\frac{2\pi}{7}
&-2\sin\frac{\pi}{7}
&-\sin\frac{3\pi}{7}
&2\sin\frac{3\pi}{7}
&-\sin\frac{\pi}{7}
&2\sin\frac{2\pi}{7}\\

-\sin\frac{3\pi}{7}
&-\sin\frac{2\pi}{7}
&\sin\frac{\pi}{7}
&\sin\frac{\pi}{7}
&\sin\frac{2\pi}{7}
&-\sin\frac{3\pi}{7}
\end{pmatrix}.
\]
Its asymptotic expansion is 
\[
\begin{aligned}
&Z_{\mathrm{CS}}(Q_{11};k)\sim_1 \frac{1}{4i\sqrt{3k}}q^{\frac{81}{112}}\Biggl[ (1+\mathrm{e}^{\pi i k})\Biggl( \sum_{p=0}^{\infty}
\frac{1}{p!}L(-2p, \psi_{168}^{(A)+(B)})\bigl(\tfrac{\pi i\tau}{168}\bigr)^p \\
& \qquad -\bigl(\tfrac{i}{\tau}\bigr)^{\frac{1}{2}}\sum_{n=1}^{\infty}\tfrac{6i}{\sqrt{21}}
\mathrm{e}^{-\frac{1}{\tau}\frac{\pi i n^2}{168}}\Bigl( \sin\tfrac{\pi}{7}\,\psi_{168}^{(3)+(39)+(45)+(81)}
-\cos\tfrac{\pi}{14}\,\psi_{168}^{(9)-(33)-(51)+(75)}-\cos\tfrac{3\pi}{14}\,\psi_{168}^{(15)+(27)+(57)+(69)} \Bigr) \Biggr) \\
& \qquad +(\mathrm{e}^{\frac{2\pi i k}{3}}+\mathrm{e}^{\frac{5\pi i k}{3}})\Biggl(\sum_{p=0}^{\infty}
\frac{1}{p!}L(-2p, \psi_{168}^{2(A)-(B)})\bigl(\tfrac{\pi i\tau}{168}\bigr)^p \\
& \qquad -\bigl(\tfrac{i}{\tau}\bigr)^{\frac{1}{2}}\sum_{n=1}^{\infty}\tfrac{6i}{\sqrt{21}}\mathrm{e}^{-\frac{1}{\tau}\frac{\pi i n^2}{168}}
\Bigl( -\cos\tfrac{3\pi}{14}\,\psi_{168}^{(1)+(13)-(29)-(41)-(43)-(55)+(71)+(83)}\\
&\quad\quad -\cos\tfrac{\pi}{14}\,\psi_{168}^{(5)+(19)+(23)-(37)-(47)+(61)+(65)+(79)}
-\sin\tfrac{\pi}{7}\,\psi_{168}^{(11)+(17)-(25)+(31)+(53)-(59)+(67)+(73)} \Bigr) \Biggr) \Biggr]
\end{aligned}
\]
 and the corresponding flat connections are listed in Table~\ref{tab:Q11-flat} with $(A)=(3)+(39)+(45)+(81)$, $(B)=-(11)-(17)+(25)-(31)-(53)+(59)-(67)-(73)$ and omitted the overall factor $\frac{1}{2i\sqrt{2}}q^{\frac{81}{112}}$.
\begin{table}[h]
\centering
\caption{Transseries and classification of flat connections for $Q_{11}$}
\label{tab:Q11-flat}
\begin{tabular}{clclc}
 CS action & Stabilizer & Type & Transseries \\
 $0$ & $SU(2)$ & central & $\frac{1}{\sqrt{6k}} \sum_{p=0}^{\infty} \frac{1}{p!} L\left(-2p,\, \psi_{168}^{(A)+(B)}\right) \left(\frac{\pi i}{168k}\right)^{p}$ \\
 $\frac{1}{2}$ & $U(2)$ & abelian & $\frac{1}{\sqrt{6k}} e^{\pi i k} \sum_{p=0}^{\infty} \frac{1}{p!} L\left(-2p,\, \psi_{168}^{(A)+(B)}\right) \left(\frac{\pi i}{168k}\right)^{p}$ \\
 $\frac{1}{3}$ & $U(2)$ & abelian & $\frac{1}{\sqrt{6k}} e^{\frac{2\pi i k}{3}}  \sum_{p=0}^{\infty} \frac{1}{p!} L\left(-2p,\, \psi_{168}^{2(A)-(B)}\right) \left(\frac{\pi i}{168k}\right)^{p}$ \\
 $\frac{5}{6}$ & $U(2)$ & abelian & $\frac{1}{\sqrt{6k}} e^{\frac{5\pi i k}{6}}  \sum_{p=0}^{\infty} \frac{1}{p!} L\left(-2p,\, \psi_{168}^{2(A)-(B)}\right) \left(\frac{\pi i}{168k}\right)^{p}$ \\
 $-\frac{75}{112}$ & $\{\pm1\}$ & non-abelian, real & $\tfrac{2\sqrt{14}}{7}\cos\frac{3\pi}{14}i^{\frac{3}{2}}  e^{-\frac{75}{112} 2\pi i k} $ \\
 $-\frac{19}{112}$ & $\{\pm1\}$ & non-abelian, real & $\tfrac{2\sqrt{14}}{7} \cos\frac{3\pi}{14} i^{\frac{3}{2}} e^{-\frac{19}{112} 2\pi i k} $ \\
 $-\frac{27}{112}$ & $\{\pm1\}$ & non-abelian, real & $\tfrac{2\sqrt{14}}{7}\cos\frac{\pi}{14}i^{\frac{3}{2}} e^{-\frac{27}{112} 2\pi i k} $ \\
 $-\frac{83}{112}$ & $\{\pm1\}$ & non-abelian, real & $\tfrac{2\sqrt{14}}{7}\cos\frac{\pi}{14} i^{\frac{3}{2}} e^{-\frac{83}{112} 2\pi i k} $ \\
         $-\frac{3}{112}$ & $\{\pm1\}$ & non-abelian, complex & 0 \\
           $-\frac{59}{112}$ & $\{\pm1\}$ & non-abelian, complex & 0 \\
\end{tabular}
\end{table}

\subsubsection{{$Z_{13}(3,3,5)$}}
For $Z_{13}$, 
the confirmed conjecture \ref{CONJ} reads as
\[
Z_{\mathrm{CS}}(Z_{13};k)=\frac{1}{4i\sqrt{3k}}q^{\frac{13}{60}}[(1+\mathrm{e}^{\pi i k})\widetilde{\Psi}_{30}^{(2)-(8)-2(12)+2(18)+(22)-(28)}+2(\mathrm{e}^{\frac{\pi i k}{3}}+\mathrm{e}^{\frac{4\pi i k}{3}})\widetilde{\Psi}_{30}^{(2)-(8)+(12)-(18)+(22)-(28)}]\bigg|_{q\to e^{2\pi i/k}}.
\]
The associated quantum modular form has basis 
\[
\vec{\psi} := \begin{pmatrix}
                \psi_{60}^{(2)-(8)+(22)-(28)} \\
                \psi_{60}^{(4)+(14)-(16)-(26)}\\
                \psi_{60}^{(6)-(24)}\\
                \psi_{60}^{(12)-(18)}
              \end{pmatrix}
\]
and $\mathcal{S}$-matrix 
\[
\mathcal{S}=\frac{2i}{\sqrt{15}}\begin{pmatrix}
      \sin\tfrac{\pi}{5} & -\sin\tfrac{2\pi}{5} & -2\sin\tfrac{2\pi}{5} & -2\sin\tfrac{\pi}{5} \\
     -\sin\tfrac{2\pi}{5} & - \sin\tfrac{\pi}{5} &-2 \sin\tfrac{\pi}{5} & 2\sin\tfrac{2\pi}{5} \\
      -\sin\tfrac{2\pi}{5} & - \sin\tfrac{\pi}{5} &  \sin\tfrac{\pi}{5} & -\sin\tfrac{2\pi}{5} \\
      - \sin\tfrac{\pi}{5} & \sin\tfrac{2\pi}{5} & -\sin\tfrac{2\pi}{5} & - \sin\tfrac{\pi}{5}
    \end{pmatrix}.
\]
Its asymptotic expansion is 
\[
\begin{aligned}
& Z_{\mathrm{CS}}(Z_{13};k)\sim_1 \frac{1}{4i\sqrt{3k}}q^{\frac{13}{60}}\Biggl[ \Biggl( \sum_{p=0}^{\infty}
\frac{1}{p!}L(-2p, \psi_{60}^{(2)-(8)-2(12)+2(18)+(22)-(28)})\bigl(\tfrac{\pi i\tau}{60}\bigr)^p \\
& \qquad-\bigl(\tfrac{i}{\tau}\bigr)^{\frac{1}{2}}\sum_{n=1}^{\infty}\tfrac{2i}{\sqrt{15}}
\mathrm{e}^{-\frac{1}{\tau}\frac{\pi i n^2}{60}}
\Bigl( (\cos\tfrac{3\pi}{10}+2\sin\tfrac{\pi}{10})\psi_{60}^{(2)-(8)+(22)-(28)}
-3\cos\tfrac{\pi}{10}\psi_{60}^{(4)+(14)-(16)-(26)}
 \Bigr) \Biggr) \\
& \qquad +2(\mathrm{e}^{\frac{\pi i k}{3}}+\mathrm{e}^{\frac{4\pi i k}{3}})\Biggl( \sum_{p=0}^{\infty}
\frac{1}{p!}L(-2p, \psi_{60}^{(2)-(8)+(12)-(18)+(22)-(28)})\bigl(\tfrac{\pi i\tau}{60}\bigr)^p \\
& \qquad -\bigl(\tfrac{i}{\tau}\bigr)^{\frac{1}{2}}\sum_{n=1}^{\infty}\tfrac{2i}{\sqrt{15}}
\mathrm{e}^{-\frac{1}{\tau}\frac{\pi i n^2}{60}}
\Bigl( (\cos\tfrac{3\pi}{10}-\sin\tfrac{\pi}{10})\psi_{60}^{(2)-(8)+(22)-(28)}
-3\cos\tfrac{\pi}{10}\psi_{60}^{(6)-(24)}-3\sin\tfrac{\pi}{10}\psi_{60}^{(12)-(18)} \Bigr) \Biggr) \Biggr]
\end{aligned}
\]
 and the corresponding flat connections are listed in Table~\ref{tab:Z13-flat} with omitted the overall factor $\frac{1}{2i\sqrt{2}}q^{\frac{13}{60}}$.
\begin{table}[h]
\centering
\caption{Transseries and classification of flat connections for $Z_{13}$}
\label{tab:Z13-flat}
\begin{tabular}{clclc}
 CS action & Stabilizer & Type & Transseries \\
 $0$ & $SU(2)$ & central & $\frac{1}{\sqrt{6k}} \sum_{p=0}^{\infty} \frac{1}{p!} L\left(-2p,\, \psi_{60}^{(2)+(22)-(8)-(28)-2(12)+2(18)}\right) \left(\frac{\pi i}{60k}\right)^{p}$ \\
 $\frac{1}{2}$ & $U(2)$ & abelian & $\frac{1}{\sqrt{6k}} e^{\pi i k} \sum_{p=0}^{\infty} \frac{1}{p!} L\left(-2p,\, \psi_{60}^{(2)+(22)-(8)-(28)-2(12)+2(18)}\right) \left(\frac{\pi i}{60k}\right)^{p}$ \\
 $\frac{2}{3}$ & $U(2)$ & abelian & $\frac{1}{\sqrt{6k}} e^{\frac{4\pi i k}{3}}  \sum_{p=0}^{\infty} \frac{1}{p!} L\left(-2p,\, \psi_{60}^{(2)+(22)-(8)-(28)+(12)-(18)}\right) \left(\frac{\pi i}{60k}\right)^{p}$ \\
 $\frac{1}{6}$ & $U(2)$ & abelian & $\frac{1}{\sqrt{6k}} e^{\frac{\pi i k}{3}}  \sum_{p=0}^{\infty} \frac{1}{p!} L\left(-2p,\, \psi_{60}^{(2)+(22)-(8)-(28)-2(12)+2(18)}\right) \left(\frac{\pi i}{60k}\right)^{p}$ \\
 $-\frac{1}{30}$ & $\{\pm1\}$ & non-abelian, real & $- \frac{4 i^{\frac{3}{2}}}{15} (\cos\frac{3\pi}{10}-\sin\frac{\pi}{10})  e^{-\frac{1}{30} 2\pi i k} $ \\
 $-\frac{8}{15}$ & $\{\pm1\}$ & non-abelian, real & $- \frac{4 i^{\frac{3}{2}}}{15} (\cos\frac{3\pi}{10}-\sin\frac{\pi}{10})  e^{-\frac{8}{15} 2\pi i k} $ \\
 $-\frac{2}{15}$ & $\{\pm1\}$ & non-abelian, real & $-4 i^{\frac{3}{2}} \cos\frac{\pi}{10} e^{-\frac{2}{15} 2\pi i k} $ \\
 $-\frac{19}{30}$ & $\{\pm1\}$ & non-abelian, real & $-4 i^{\frac{3}{2}} \cos\frac{\pi}{10} e^{-\frac{2}{15} 2\pi i k}  $ \\     
 $-\frac{13}{15}$ & $\{\pm1\}$ & non-abelian, real & $- \frac{8i^{\frac{3}{2}}}{15} (\cos\frac{3\pi}{10}-\sin\frac{\pi}{10})  e^{-\frac{13}{15} 2\pi i k} $ \\
 $-\frac{11}{30}$ & $\{\pm1\}$ & non-abelian, real & $- \frac{8i^{\frac{3}{2}}}{15} (\cos\frac{3\pi}{10}-\sin\frac{\pi}{10})  e^{-\frac{11}{30} 2\pi i k} $ \\
\end{tabular}
\end{table}

\subsubsection{$S_{11}(2,5,6)$}
For $S_{11}$, 
the confirmed conjecture \ref{CONJ} reads as
\[
\begin{aligned}
Z_{\mathrm{CS}}(S_{11};k)=\frac{1}{4\mathrm{i}\sqrt{k}}q^{\frac{43}{60}}
\Bigl[&(1+2\mathrm{e}^{\frac{3}{4}\pi\mathrm{i}k}+\mathrm{e}^{\pi\mathrm{i}k})
\widetilde{\Psi}_{120}^{(4)+(44)-(76)-(116)}\\
&+(1-\mathrm{e}^{\pi\mathrm{i}k})
\widetilde{\Psi}_{120}^{-(14)+(26)-(34)+(46)-(74)+(86)-(94)+(106)}\\
&+(1-2\mathrm{e}^{\frac{3}{4}\pi\mathrm{i}k}+\mathrm{e}^{\pi\mathrm{i}k})
\widetilde{\Psi}_{120}^{-(16)-(56)+(64)+(104)}
\Bigr] \bigg|_{q\to e^{2\pi i/k}}. 
\end{aligned}
\]
The associated quantum modular form has basis 
\[
\vec{\psi} := \begin{pmatrix}
                \psi_{240}^{(2)+(22)-(38)-(58)+(62)+(82)-(98)-(118)}\\
                \psi_{240}^{(4)+(44)-(76)-(116)} \\
                \psi_{240}^{(6)-(54)+(66)-(114)} \\
                \psi_{240}^{(8)-(32)+(88)-(112)} \\
                \psi_{240}^{(12)-(108)} \\
                \psi_{240}^{(14)-(26)+(34)-(46)+(74)-(86)+(94)-(106)}\\
                \psi_{240}^{(16)+(56)-(64)-(104)} \\
                \psi_{240}^{(18)-(42)+(78)-(102)} \\
                \psi_{240}^{(24)-(96)} \\
                \psi_{240}^{(28)-(52)+(68)-(92)} \\
                \psi_{240}^{(36)-(84)} \\
                \psi_{240}^{(48)-(72)} 
              \end{pmatrix}
\]
and $\mathcal{S}$-matrix with $A=\sin\frac{\pi}{5}$, $B=\sin\frac{2\pi}{5}$
\[
\mathcal{S}=-\frac{i}{\sqrt{15}}\begin{pmatrix}
  0 & 2B & 0 & -2A & 4A & 0 & 2B & 0 & 4B & 2A & 4B & 4A \\
  B & -A & 2A & B & 2B & A & A & 2B & 2A & B & -2A & -2B \\
  0 & 2A & 0 & 2B & 2B & 0 & 2A & 0 & -2A & -2B & -2A & 2B \\
  -A & B & 2B & A & 2A & B & -B & -2A & -2B & A & 2B & -2A \\
  A & B & B & A & -A & -B & -B & -A & B & A & -B & A \\
  0 & 2A & 0 & 2B & -4B & 0 & 2A & 0 & 4A & -2B & 4A & -4B \\
  B & A & 2A & -B & -2B & A & -A & 2B & -2A & -B & 2A & 2B \\
  0 & 2B & 0 & -2A & -2A & 0 & 2B & 0 & -2B & 2A & -2B & -2A \\
  B & A & -A & -B & B & A & -A & -B & A & -B & -A & -B \\
  A & B & -2B & A & 2A & -B & -B & 2A & -2B & A & 2B & -2A \\
  B & -A & -A & B & -B & A & A & -B & -A & B & A & B \\
  A & -B & B & -A & A & -B & B & -A & -B & -A & B & -A 
\end{pmatrix}.
\]
Its asymptotic expansion is 
\[
\begin{aligned}
Z_{\mathrm{CS}}(S_{11};k)
& \sim_1 \frac{1}{4i\sqrt{k}}q^{\frac{43}{60}}\Biggl[ \Biggl( \sum_{p=0}^{\infty}
\frac{1}{p!}L(-2p, \psi_{120}^{(A)+(B)+(C)})\bigl(\tfrac{\pi i\tau}{240}\bigr)^p\\
&\quad+\bigl(\tfrac{i}{\tau}\bigr)^{\frac{1}{2}}\tfrac{2i}{\sqrt{15}}\sum_{n=1}^{\infty}
\mathrm{e}^{-\frac{1}{\tau}\frac{\pi i n^2}{240}}
\Bigl( -2\sin\tfrac{\pi}{5}\psi_{240}^{(4)+(44)-(76)-(116)} +2\sin\tfrac{2\pi}{5}\psi_{240}^{(28)-(52)+(68)-(92)}\\
&\quad+4\sin\tfrac{2\pi}{5}\psi_{240}^{(12)-(108)}-4\sin\tfrac{\pi}{5}\psi_{240}^{(36)-(84)}   \Bigr) \Biggr) \\
&\qquad+2\mathrm{e}^{\frac{3\pi i k}{4}}\Biggl( \sum_{p=0}^{\infty}
\frac{1}{p!}L(-2p, \psi_{120}^{(A)-(C)})\bigl(\tfrac{\pi i\tau}{240}\bigr)^p\\
&\quad+\bigl(\tfrac{i}{\tau}\bigr)^{\frac{1}{2}}\tfrac{2i}{\sqrt{15}}\sum_{n=1}^{\infty}
\mathrm{e}^{-\frac{1}{\tau}\frac{\pi i n^2}{240}}
\Bigl( \sin\tfrac{2\pi}{5}\psi_{240}^{(2)+(22)-(38)-(58)+(62)+(82)-(98)-(118)} \\
&\quad+\sin\tfrac{\pi}{5}\psi_{240}^{(14)-(26)+(34)-(46)+(74)-(86)+(94)-(106)}\\
&\quad+2\sin\tfrac{\pi}{5}\psi_{240}^{(6)+(66)-(54)-(114)}
-2\sin\tfrac{2\pi}{5}\psi_{240}^{(18)-(42)+(78)-(102)}  \Bigr) \Biggr)\\
&\qquad+\mathrm{e}^{\pi i k}\Biggl( \sum_{p=0}^{\infty}
\frac{1}{p!}L(-2p, \psi_{120}^{(A)-(B)+(C)})\bigl(\tfrac{\pi i\tau}{240}\bigr)^p\\
&\quad+\bigl(\tfrac{i}{\tau}\bigr)^{\frac{1}{2}}\tfrac{2i}{\sqrt{15}}\sum_{n=1}^{\infty}
\mathrm{e}^{-\frac{1}{\tau}\frac{\pi i n^2}{240}}
\Bigl( 2\sin\tfrac{2\pi}{5}\psi_{240}^{(8)-(32)+(88)-(112)} +2\sin\tfrac{\pi}{5}\psi_{240}^{(16)+(56)-(64)-(104)}\\
&\quad+4\sin\tfrac{\pi}{5}\psi_{240}^{(24)-(96)}-4\sin\tfrac{2\pi}{5}\psi_{240}^{(48)-(72)} \Bigr)\Biggr) \Biggr]
\end{aligned}
\]
 with $(A)=(4)+(44)-(76)-(116)$, $(B)=-(14)+(26)-(34)+(46)-(74)+(86)-(94)+(106)$, $(C)=-(16)-(56)+(64)+(104)$ and the corresponding flat connections are listed in Table~\ref{tab:S11-flat} and omitted the overall factor $\frac{1}{2i\sqrt{2}}q^{\frac{43}{60}}$.
\begin{table}[h]
\centering
\caption{Transseries and classification of flat connections for $S_{11}$}
\label{tab:S11-flat}
\begin{tabular}{clclc}
 CS action & Stabilizer & Type & Transseries \\
 $0$ & $SU(2)$ & central & $\frac{1}{\sqrt{2k}} \sum_{p=0}^{\infty} \frac{1}{p!} L\left(-2p,\, \psi_{240}^{(A)+(B)+(C)}\right) \left(\frac{\pi i}{240k}\right)^{p}$ 
 \\
 $\frac{3}{8}$ & $U(2)$ & abelian & $\frac{2}{\sqrt{2k}} e^{\frac{3\pi i k}{4}}\sum_{p=0}^{\infty} \frac{1}{p!} L\left(-2p,\, \psi_{240}^{(A)-(C)}\right) \left(\frac{\pi i}{240k}\right)^{p}$ 
 \\
 $\frac{1}{2}$ & $U(2)$ & abelian & $\frac{1}{\sqrt{2k}} e^{\pi i k} \sum_{p=0}^{\infty} \frac{1}{p!} L\left(-2p,\, \psi_{240}^{(A)-(B)+(C)}\right) \left(\frac{\pi i}{240k}\right)^{p}$ 
 \\
 
 $-\frac{19}{30}$ & $\{\pm1\}$ & non-abelian, real & $- \frac{8 i^{\frac{3}{2}}}{\sqrt{30}} \sin\frac{2\pi}{5} e^{-\frac{19}{30} 2\pi i k} $ 
 \\
 $-\frac{3}{10}$ & $\{\pm1\}$ & non-abelian, real & $- \frac{8 i^{\frac{3}{2}}}{\sqrt{30}} \sin\frac{2\pi}{5} e^{-\frac{3}{10} 2\pi i k} $ 
 \\
 $-\frac{7}{10}$ & $\{\pm1\}$ & non-abelian, real & $- \frac{8 i^{\frac{3}{2}}}{\sqrt{30}} \sin\frac{\pi}{5} e^{-\frac{7}{10} 2\pi i k} $ 
 \\
 $-\frac{1}{30}$ & $\{\pm1\}$ & non-abelian, complex & 0 \\
\end{tabular}
\end{table}

\subsubsection{$W_{13}(3,4,4)$}
For $W_{13}$, 
the confirmed conjecture \ref{CONJ} reads as
\[
\begin{aligned}
Z_{\mathrm{CS}}(W_{13};k)=\frac{1}{8i\sqrt{k}}q^{\frac{5}{24}}&[2\widetilde{\Psi}_{24}^{(2)-2(8)-(10)+(14)+2(16)-(22)}
+4\mathrm{e}^{\frac{5\pi i k}{4}}\widetilde{\Psi}_{24}^{(2)-(10)+(14)-(22)}\\
&+2\mathrm{e}^{\pi ik}\widetilde{\Psi}_{24}^{(2)+2(8)-(10)+(14)-2(16)-(22)}]\bigg|_{q\to e^{2\pi i/k}}.
\end{aligned}
\]
The associated quantum modular form has basis 
\[
\vec{\psi} := \begin{pmatrix}
                \psi_{12}^{(1)-(5)} \\
                \psi_{12}^{(2)+(4)}
              \end{pmatrix}
\]
and $\mathcal{S}$-matrix 
\[
\mathcal{S}=-i\begin{pmatrix}
               0 & 1 \\
               1 & 0 
             \end{pmatrix}.
\]
Its asymptotic expansion is 
\[
\begin{aligned}
Z_{\mathrm{CS}}(W_{13};k)
& \sim_1 \frac{1}{4i\sqrt{k}}q^{\frac{5}{24}}\Biggl[ \Biggl( \sum_{p=0}^{\infty}
\frac{1}{p!}L(-2p, \psi_{48}^{(2)-2(8)-(10)+(14)+2(16)-(22)})\bigl(\tfrac{\pi i\tau}{48}\bigr)^p\\
&\quad-i\bigl(\tfrac{i}{\tau}\bigr)^{\frac{1}{2}}\sum_{n=1}^{\infty}
\mathrm{e}^{-\frac{1}{\tau}\frac{\pi i n^2}{48}}
\Bigl( (\psi_{48}^{(2)-(10)+(14)-(22)}-2\psi_{48}^{(4)-(20)} \Bigr) \Biggr) \\
& \qquad +2\mathrm{e}^{\frac{5\pi i k}{4}}\Biggl( \sum_{p=0}^{\infty}
\frac{1}{p!}L(-2p, \psi_{48}^{(2)-(10)+(14)-(22)})\bigl(\tfrac{\pi i\tau}{48}\bigr)^p\\
&\quad+i\bigl(\tfrac{i}{\tau}\bigr)^{\frac{1}{2}}\sum_{n=1}^{\infty}
\mathrm{e}^{-\frac{1}{\tau}\frac{\pi i n^2}{48}}
\Bigl( \psi_{48}^{(4)+(8)-(16)-(20)} \Bigr) \Biggr)\\
& \qquad +\mathrm{e}^{\pi i k}\Biggl( \sum_{p=0}^{\infty}
\frac{1}{p!}L(-2p, \psi_{48}^{(2)+2(8)-(10)+(14)-2(16)-(22)})\bigl(\tfrac{\pi i\tau}{48}\bigr)^p \\ &\quad-i\bigl(\tfrac{i}{\tau}\bigr)^{\frac{1}{2}}\sum_{n=1}^{\infty}
\mathrm{e}^{-\frac{1}{\tau}\frac{\pi i n^2}{48}}
\Bigl( -\psi_{48}^{(2)-(10)+(14)-(22)}-2\psi_{48}^{(8)-(16)} \Bigr) \Biggr) \Biggr]
\end{aligned}
\]
 and the corresponding flat connections are listed in Table~\ref{tab:W13-flat} with omitted the overall factor $\frac{1}{2i\sqrt{2}}q^{\frac{5}{24}}$.
\begin{table}[h]
\centering
\caption{Transseries and classification of flat connections for $W_{13}$}
\label{tab:W13-flat}
\begin{tabular}{clclc}
 CS action & Stabilizer & Type & Transseries \\
 $0$ & $SU(2)$ & central & $\frac{1}{\sqrt{2k}} \sum_{p=0}^{\infty} \frac{1}{p!} L\left(-2p,\, \psi_{48}^{(2)+(14)-(10)-(22)-2(8)+2(16)}\right) \left(\frac{\pi i}{48k}\right)^{p}$ 
 \\
 $\frac{1}{2}$ & $U(2)$ & abelian & $\frac{1}{\sqrt{2k}} e^{\pi i k}\sum_{p=0}^{\infty} \frac{1}{p!} L\left(-2p,\, \psi_{48}^{(2)+(14)-(10)-(22)+2(8)-2(16)}\right) \left(\frac{\pi i}{48k}\right)^{p}$ 
 \\
 $\frac{5}{8}$ & $U(2)$ & abelian & $\frac{1}{\sqrt{2k}} e^{\frac{5\pi i k}{4}} \sum_{p=0}^{\infty} \frac{1}{p!} L\left(-2p,\, \psi_{48}^{(2)+(14)-(10)-(22)}\right) \left(\frac{\pi i}{48k}\right)^{p}$ 
 \\
 $-\frac{1}{24}$ & $\{\pm1\}$ & non-abelian, real & $- \frac{\sqrt{2}i^{\frac{3}{2}}}{3} e^{-\frac{1}{24} 2\pi i k} $ 
 \\
 $-\frac{3}{10}$ & $\{\pm1\}$ & non-abelian, real & $\sqrt{2} i^{\frac{3}{2}}  e^{-\frac{1}{6} 2\pi i k} $ 
 \\
 $-\frac{13}{24}$ & $\{\pm1\}$ & non-abelian, real & $ \frac{4\sqrt{2}i^{\frac{3}{2}}}{3} e^{-\frac{13}{24} 2\pi i k} $ 
 \\
\end{tabular}
\end{table}

\clearpage



\section{Conclusions and Perspectives}

In the current paper, we explore the GPPV invariants of the Seifert manifold associated with the Arnold unimodal singularities in view of their relation to WRT invariants, asymptotics and quantum modularity by resurgence theory.

We would like to understand the Arnold strange duality among the unimodal singularities from the singularity structure in the Borel plane in the framework of resurgence theory. For example, can we find the Gabrielov numbers or Dolgachev numbers from the Borel singularities structures?  Are there any singularities on the Borel plane that are {\it not} coming from the complex flat connections ("{\it Black swans} in the complex Chern-Simons theory", \cite{Gukov24})?

Hikami(\cite{Hikami11}) noticed the duality between the linking pairing corresponding to the Arnold strange duality. We also quote him (\cite{Hikami11}) "It is not clear at this stage whether there exists duality for the classical Chern-Simons invariant and the decomposed perturbative invariants". The current paper can be viewed as an attempt towards this direction even though the situation is still not clear. For example, is it possible to find any relation between the Chern-Simons invariants for the non-abelian flat connections of dual pairs?

Another interesting question inspired by Hikami is to recover the singularity from the GPPV invariants as did by Hikami (\cite{Hikami06}) for the WRT invariants.

Concerning the relation between GPPV invariants and the singularity theory, we should also mention the recent work by Gukov-Katzarkov-Svoboda (\cite{GKS25}) on GPPV invariants in terms of the splice diagrams in the theory of normal surface singularities which are in the same flavor as those above.

In the case of pairwise coprime $p_i(i=1,2,3)$,  
the connected components of the character variety of the $SL(2,\mathbb{C})$ Chern-Simons theory on Seifert fibered integral homology three sphere are characterized combinatorically (\cite{AHLMSS25}), which facilitate the study of GPPV invariants. We hope to get similar characterizations for our case at hand.


We would also like to understand the relations between the resurgence viewpoint and other ways to study the duality among these unimodal singularities (like the viewpoints from the weight system (\cite{Saito98}), 
the polar duality and the mirror symmetry of K3 surfaces(\cite{Roan99, Kobayashi08, Hikami11})). Once this latter is understood, one contemplates that perhaps the whole picture could be generalized to more general setting of Berglund-H\"{u}bsch duality of invertible polynomials in  homological mirror symmetry(\cite{Ebeling17}), and even shed some light on the gauge theory/string duality.

We leave these problems for the accompany followup.

\section*{Tool Use}
ChatGPT (OpenAI) were used to assist with preliminary checks of algebraic manipulations and symbolic calculations. All content was finally reviewed and checked by the author, who takes full responsibility for the final manuscript.


\begin{thebibliography}{00}

\bibitem[AHLMSS25]{AHLMSS25}
J. E. Andersen, L. Han, Y. Li, W. E. Misterg{\aa}rd, D. Sauzin and S. Sun, {\it A proof of Witten's asymptotic expansion conjecture for the WRT invariant of Seifert fibered homology spheres}, preprint (2025), arXiv: 2510.10678.


\bibitem[AM22]{AM22}
J. E. Andersen and W. Misteg{\aa}rd,
\emph{Resurgence analysis of quantum invariants of Seifert fibered homology spheres},
Journal of the London Math. Soc. \textbf{105} (2022), no. 2, 709--764.


\bibitem[AGLV98]{AGLV98}
V. I. Arnold, V. V. Goryunov, O. V. Lyashko and V. A. Vasilev, {\it Singularity Theory I}, Springer, Berlin, 1998.

\bibitem[CCFGH19]{CCFGH19}
M. C. N. Cheng, S. Chun, F. Ferrari, S. Gukov and S. M. Harrison, {\it 3d modularity}, J. High Energy Phys. {\bf 2019}, no. 10, article no. 010, arXiv: 1809.10148.


\bibitem[Ebeling17]{Ebeling17}
W. Ebeling,
{\it Homological mirror symmetry for singularities}, in 
Representation theory-current trends and perspectives, EMS Ser. Congr. Rep., European Mathematical Society (EMS), Z\"{u}rich, (2017), 75-107.

\bibitem[Gukov24]{Gukov24}
S. Gukov, {\it Black swans and going to the other side with resurgent analysis}, conference talk at {\it Resurgence Theory in Mathematical Physics}, Chern Institute of Mathematics, Tianjin, 2024 June.

{\bibitem[GKS25]{GKS25}
S. Gukov, L. Katzarkov and J. Svoboda,
{\it $\widehat{Z}$ and Splice Diagrams},
SIGMA {\bf 21} (2025), 073, 30 pages,
arXiv:2304.00699.}


\bibitem[GM21]{GM21}
S. Gukov and C. Manolescu, {\it A two-variable series for knot complements}, Quantum Topol. {\bf 12} (2021), 1-109.

\bibitem[GMP16]{GMP16}
S. Gukov, M. Mari\~{n}o and P. Putrov, {\it Resurgence in complex Chern-Simons theory}, preprint, 2016, arXiv: 1605.07615.

\bibitem[GPV17]{GPV17}
S. Gukov, P. Putrov and C. Vafa, {\it Fivebranes and $3$-manifold homology.} J. High Energy Phys. {\bf 2017}, no. 7, article no. 071, arXiv: 1602.05302.

\bibitem[GPPV20]{GPPV20}
S. Gukov, D. Pei, P. Putrov and C. Vafa, {\it BPS spectra and $3$-manifolds invariants.} J. Knot Theory Ramifications Vol. {\bf 29} (2020), no. 2, artical no. 2040003, arXiv: 1701.06567.

\bibitem[HLSS23]{HLSS23}
L. Han, Y. Li, D. Sauzin and S. Sun, {\it Resurgence and partial theta series}, Funct. Anal. Appl. {\bf 57} (2023), 248-265.

\bibitem[Hikami06]{Hikami06}
K. Hikami, {\it On the quantum invariant for the spherical Seifert manifold}, Commun. Math. Phys. {\bf 268} (2006), 285-319.

\bibitem[Hikami08]{Hikami08}
K. Hikami,
{\it Duality of linking pairing in Arnold's singularities},
Proc. Japan Acad. Ser. A Math. Sci. {\bf 84} (2008), no. 7, 81--86.

\bibitem[Hikami11]{Hikami11} 
K. Hikami, \textit{Decomposition of Witten-Reshetikhin-Turaev invariant: linking pairing and modular forms}, AMS/IP Studies in Advanced Mathematics, Vol. {\bf 50}, (2011), 131-151.

\bibitem[KK80]{Kawauchi80}
A. Kawauchi and S. Kojima, \textit{Algebraic classification of linking pairings on 3-manifolds}, Math. Ann. {\bf 253}, (1980), 29--42.

\bibitem[Kobayashi08]{Kobayashi08}
M. Kobayashi,
{\it Duality of weights, mirror symmetry and Arnold's strange duality},
Tokyo J. Math. \textbf{31} (2008), 225-251.


\bibitem[LR99]{LR99}
R. Lawrence and L. Rozansky, {\it Witten-Reshetikhin-Turaev invariants of Seifert manifolds}, Commun. Math. Phys. {\bf 205} (1999), 287-314.

\bibitem[LZ99]{LZ99}
R. Lawrence and D. Zagier, {\it Modular forms and quantum invariants of $3$-manifolds}, Asian J. Math. {\bf 3} (1999), 93-107


\bibitem[MT24]{MT24}
T. Matsusaka and Y. Terashima,
\emph{Modular transformations of homological blocks for Seifert fibered homology 3-spheres},
 Commun. Math. Phys. \textbf{405} (2024), no. 2, 48.

\bibitem[MM22]{MM22}
A.~Mori and Y.~Murakami,
\emph{Witten-{R}eshetikhin-{T}uraev invariants, homological blocks, and quantum modular forms for unimodular plumbing {H}-graphs},
SIGMA Symmetry Integrability Geom. Methods Appl. \textbf{18} (2022), Paper No.~034.


\bibitem[OW71]{OW71}
P. Orlik and P. Wagreich,
{\it Isolated singularities of algebraic surfaces with \(\mathbb{C}^*\) action},
Ann. of Math. {\bf 93} (2) (1971), 205-228.

\bibitem[RT91]{RT91}
N. Yu. Reshetikhin and V. G. Turaev, {\it Invariants of $3$-manifolds via link polynomials and quantum groups}, Invent. Math. {\bf 103} (1991), 547-597.


\bibitem[Roan99]{Roan99}
S.-S. Roan,
{\it Mirror symmetry and Arnold's duality},
J. Math. Sci. \textbf{94} (1999), 1237-1253.


\bibitem[Rozansky95]{Rozansky95}
L. Rozansky, {\it A large $k$ asymptotics of Witten's invariant of Seifert manifolds}, Commun. Math. Phys. {\bf 171} (1995), 279-322.


\bibitem[Saito98]{Saito98}
K. Saito,
{\it Duality for regular system of weights}, Asian J. Math. \textbf{2} (1998), 983-1047.



\bibitem[Witten89]{Witten89}
E. Witten, {\it Quantum field theory and the Jones polynomial}, Commun. Math. Phys. {\bf 121} (1989), 351-399.


\bibitem[Zagier01]{Zagier01}
D. Zagier, {\it Vassiliev invariants and the strange hope of a quantum modular form}, Ann. de l'Institut Fourier {\bf 51} (2001), no. 4, 1083--1104.


\bibitem[Zagier10]{Zagier10}
D. Zagier, {\it Quantum modular forms}, Quanta of Maths {\bf 11} (2010), 659-675.

\end{thebibliography}
\end{document}